\documentclass{aa}

\def\var{OGLE-BLG-ECL-275974}

\usepackage{graphicx}
\usepackage{tabularx}
\usepackage{txfonts}
\usepackage{lineno}
\usepackage[hidelinks]{hyperref}
\usepackage{csquotes}
\usepackage{booktabs}
\usepackage{float}
\makeatletter
\renewcommand*{\aa@pageof}{, page \thepage{} of \pageref*{LastPage}}
\makeatother
\msnr{aa62640-26}
\date{Accepted 29 November 2026}
\begin{document} 

  \title{Testing nodal disk precession with eclipse timings and profile variability in OGLE-BLG-ECL-275974}
   \author{R.E.\,Mennickent
          \inst{1}
                   \and
          G.\,Djura\v{s}evi\'c
     \inst{2,3}
          \and 
             J.\,Petrovi\'c
             \inst{2} 
          \and
          I.\,Soszy{\'n}ski
          \inst{4}
          }
   \institute{Universidad de Concepci\'on, Departamento de Astronom\'{\i}a, Casilla 160-C, Concepci\'on, Chile\\
              \email{rmennick@udec.cl}
         \and
             Astronomical Observatory, Volgina 7, 11060 Belgrade 38, Serbia
                     \and
                     Isaac Newton Institute of Chile, Yugoslavia Branch, 11060, Belgrade, Serbia       
                     \and
                     Astronomical Observatory, University of Warsaw, Al. Ujazdowskie 4, 00-478 Warszawa, Poland
             }

\authorrunning{Mennickent, Djura\v{s}evi\'c, Petrovi\'c, and Soszy\'nski}
\titlerunning{Testing nodal precession in OGLE-BLG-ECL-275974}

  \abstract
   {Double Periodic Variables are interacting binaries with unexplained long
   photometric cycles.  Eclipsing systems test whether these cycles arise from
   changes in disk orientation or mass transfer coupled to changes in eclipse
   morphology.}
   {We characterize the long-term behavior and evolutionary state of
   OGLE-BLG-ECL-275974 and test whether nodal precession or long-cycle disk variability
   explains its eclipse timings.}
   {We analyzed 32.5 yr of Optical Gravitational Lensing Experiment (OGLE), Massive Compact Halo Object (MACHO), and Expérience de Recherche d'Objets Sombres (EROS) photometry.  Period searches
   and Roche-geometry fits to 20 OGLE $I$-band curves resolved in long-cycle
   phase were combined with eclipse centers measured at the vertices of
   local parabolic fits and with profile
   decomposition.  Synthetic light curves tested precessing disks, localized
   disk emission, and donor asymmetries; binary-evolution calculations
   examined plausible progenitors.}
   {We obtain $P_{\rm orb}=15\fd05307(5)$ and a global long period of
   450\fd3(5).  The light-curve solutions give a high-inclination semidetached
   system with $q\simeq0.26$ and an optically thick disk whose dimensions have fractional rms scatters about 11\%, across the 20 long-phase bins.
   A relative mass-transfer proxy changes by a factor of 2.5,
   and the configuration is consistent with non-conservative evolution
   involving a stripped donor.  Both photometric eclipse minima vary with
   long-cycle phase.  The secondary-eclipse displacement is 9.3 times larger
   than the primary displacement, whereas the tested disk-only models predict the
   opposite hierarchy and larger fixed-phase photometric variations.  A
   diagnostic donor-asymmetry plus precession model matches the timing
   amplitudes and secondary phase but fails independent photometric tests.  Ingress--egress shape differences vary almost in phase
   with the secondary center displacement, indicating a morphological
   contribution.}
   {The long cycle involves coordinated changes in disk structure,
   impact-region emission, and eclipse morphology rather than a simple shift
   in conjunction time. Nodal precession remains plausible but is not
   established as necessary; none of the tested configurations provides a
   joint timing and photometric explanation.}
\maketitle
\nolinenumbers

\section{Introduction}

Mass and angular-momentum exchange governs the evolution of close binaries
and can produce stripped stars, compact systems, mergers, or supernova
progenitors \citep{2012Sci...337..444S}. Double Periodic Variables (DPVs)
typically contain a hot B-type gainer surrounded by an accretion disk and an
evolved Roche-lobe-filling donor of spectral type A, F, or K. Their orbital
modulation is accompanied by a long photometric cycle with a mean
$P_{\rm long}/P_{\rm orb}\simeq33$, whose origin remains uncertain
\citep{Mennickent2003,Mennickent2017,2025A&A...701A..90G}.

Two proposed mechanisms are cyclic mass transfer driven by a donor dynamo
\citep{2017A&A...602A.109S} and nodal precession of a tilted disk. In the first,
Applegate-type changes in the donor quadrupole moment modulate its radius and
mass loss through L1. In the second, companion torques produce retrograde
precession; nearly rigid motion requires internal communication faster than
precession \citep{1995MNRAS.274..987P,1998MNRAS.299L..32L}. Such torques
precess an existing tilt but do not explain its excitation or maintenance.
For DPVs, \citet{2026ApJ..1000..130J} showed how the changing projected disk
area can generate single- or double-wave long cycles.

We analyze 32.5 yr of photometry of the fully eclipsing system \var,
first reported by \citet{2016AcA....66..405S}, to distinguish changes in
conjunction time from displacements of the photometric minima caused by
variable eclipse morphology. The system is also MACHO 104.20255.1206 and
Gaia DR3 4063100570245826304, at
$\alpha_{2000}=18{:}03{:}27.99$, $\delta_{2000}=-27{:}43{:}43.11$, with
$V=17.637$, $G=17.049$, and $I=15.866$ mag.
Gaia DR3 lists a statistically estimated distance of 1001.25 pc and
$A_G=1.54$ mag\footnote{https://simbad.cfa.harvard.edu/simbad/;
https://gea.esac.esa.int/archive/}.
Previous periods were $15\fd053288\pm0\fd00022$ and
$451\fd22\pm0\fd37$ \citep{2021ApJ...922...30R}.

The phase-resolved coplanar fits describe the observed orbital profiles;
they do not identify the mechanism coordinating their long-cycle changes.
Motivated by the precession hypothesis of \citet{2026ApJ..1000..130J}, we
therefore test whether changing disk orientation, prescribed coplanar disk
variability, or donor asymmetries can generate the measured eclipse
displacements while respecting the photometry. These are tests of specified
configurations, not an exhaustive selection between coplanar and precessing
disks. We present the measurements before the coplanar fits and synthetic tests.

\section{Photometric observations}\label{sec:observations}

\begin{table*}
\centering
\caption{Photometric observations used in this work.}
\label{tab:photometric_observations}
\begin{tabular}{llrrrr}
\hline\hline
Source & Band & $N$ & $\mathrm{HJD}'_{\rm start}$ & $\mathrm{HJD}'_{\rm end}$ & mean $\pm$ RMS (mag) \\
\hline
MACHO & $B_M$ & 1613 & -945.7056 & 1472.9041 & -6.608 $\pm$ 0.262 \\
MACHO & $R_M$ & 1637 & -945.7056 & 1472.9041 & -5.689 $\pm$ 0.322 \\
EROS & $B_E$ & 513 & 493.8788 & 2403.7901 & 17.219 $\pm$ 0.311 \\
EROS & $R_E$ & 520 & 493.8788 & 2208.5382 & 16.023 $\pm$ 0.229 \\
OGLE & $I$ & 10198 & 5260.8782 & 10916.6152 & 16.004 $\pm$ 0.180 \\
OGLE & $V$ & 217 & 5266.8577 & 10913.6380 & 17.814 $\pm$ 0.343 \\
\hline
\end{tabular}
\tablefoot{$\mathrm{HJD}' = \mathrm{HJD} - 2450000$. MACHO times were converted from MJD to heliocentric HJD. RMS denotes the standard deviation.}
\end{table*}

\begin{figure*}
\centering
\includegraphics[width=\textwidth]{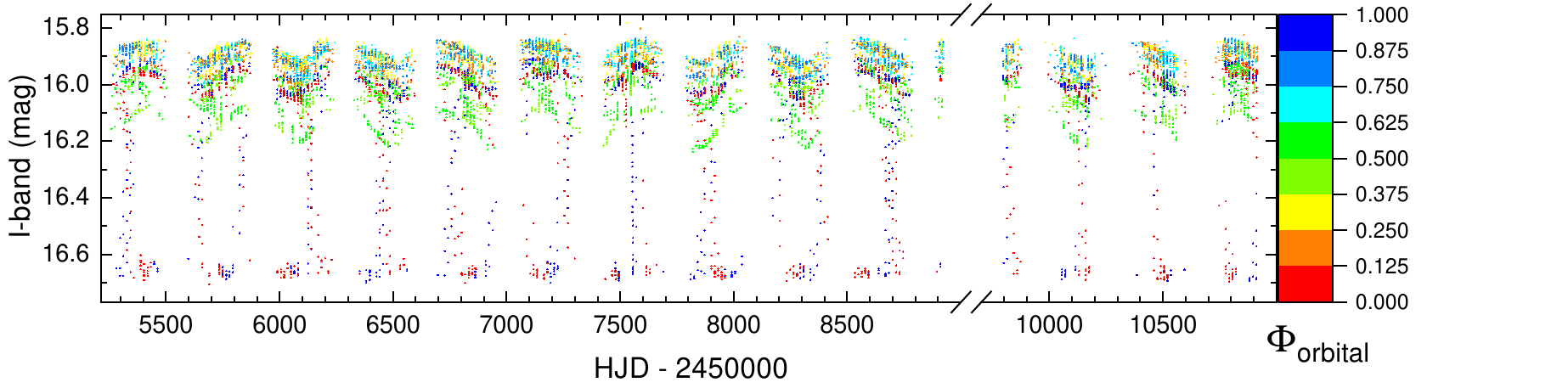}
\caption{OGLE $I$-band light curve of \var. The uncertainty of a single measurement is on average 0\fm006. Colors indicate different orbital phases.}
\label{fig:Iband}
\end{figure*}

We analyzed 14698 observations spanning 32.5 yr from OGLE, MACHO, and EROS
(Table~\ref{tab:photometric_observations}). OGLE provides Cousins $I$ and
supplementary Johnson $V$ photometry \citep{2015AcA....65....1U}; its complete
$I$ series is shown in Fig.~\ref{fig:Iband}. MACHO measured simultaneous
non-standard blue and red passbands, $B_{\rm M}$ and $R_{\rm M}$
\citep{2000ApJ...542..281A}. EROS likewise provides simultaneous $B_{\rm E}$
and $R_{\rm E}$ measurements; its red response is close to Cousins $I$ and
its blue response lies approximately between $V$ and $R$
\citep{2007A&A...469..387T}. We retain each survey's photometric system;
uncertainties and time coverage are listed in Table~\ref{tab:photometric_observations}.

\subsection{MACHO and EROS colors}

Simultaneous $(B_{\rm M}-R_{\rm M})$ and $(B_{\rm E}-R_{\rm E})$ measurements
provide relative color diagnostics within each survey, not interchangeable
standard colors. Figure~\ref{fig:eros_macho_cmd} shows all measurements colored
by the global linear long phase (Eq.~\ref{eq:global_long}). EROS becomes
fainter and redder in deep eclipses, consistent with changing contributions
from stars and disk. MACHO has an additional blue--faint extension near
primary eclipse, associated with larger errors, especially in $R_{\rm M}$;
a photometric-error cut strongly reduces it. We therefore do not identify
that extension as an intrinsic color state.

Orbital- and long-phase bins show modest EROS color changes, particularly
around secondary eclipse and quadrature, whereas MACHO is less conclusive.
These non-standard colors support wavelength-dependent variability but do not
establish an absolute temperature scale. OGLE $I$ remains the primary
light-curve constraint; both surveys provide complementary, qualitative
color checks.

\section{Orbital and long-cycle ephemerides}\label{sec:ephemerides}

\label{sec:periods}

Periods were searched in the OGLE
$I$-band light curve using the Lafler--Kinman statistic
\citep{1965ApJS...11..216L}, which minimizes the dispersion
between consecutive points in the phased light curve for each trial period.
We performed a time-frequency analysis of the long cycle using the
weighted wavelet $Z$-transform (WWZ) formalism of \citet{1996AJ....112.1709F}.

\begin{figure}
\centering
\includegraphics[width=8.5cm]{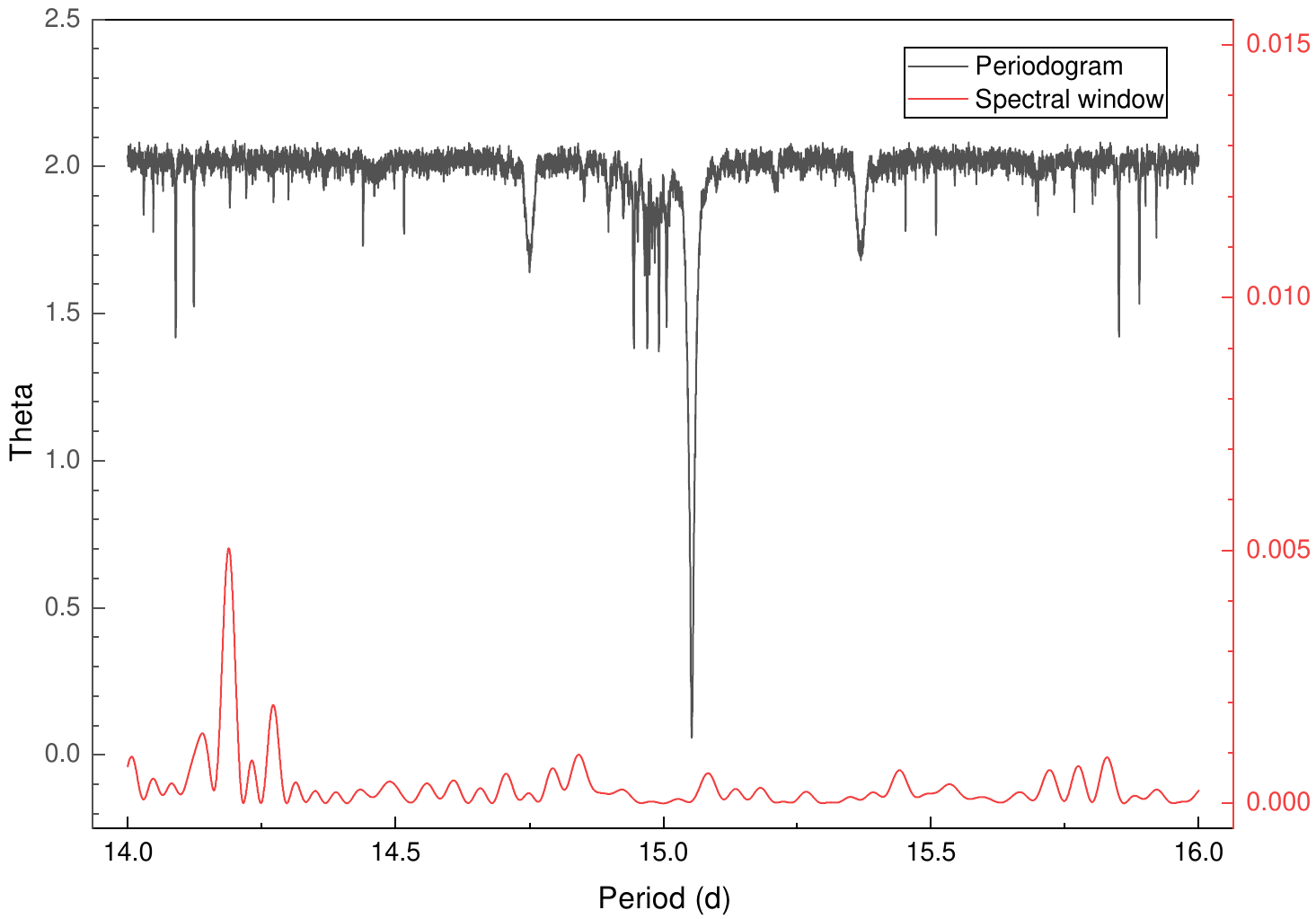}
\caption{Lafler--Kinman periodogram and spectral window for the OGLE $I$-band data.}
\label{fig:periodogram}
\end{figure}

The $I$-band light curve shows the deep eclipses of a high-inclination binary together with a modulation on a timescale of several hundred days (Fig.~\ref{fig:Iband}). A Lafler--Kinman periodogram yielded an initial orbital period of $15.05\pm0.12$ d (Fig.~\ref{fig:periodogram}).

We measured primary minima from eclipse templates in MACHO, EROS, and
OGLE $I$, and from the faintest in-eclipse point in sparse OGLE $V$
(Table~\ref{tab:oc_minima}). A linear fit starting from the trial period and
$\mathrm{HJD}_{\rm min}=2455252\fd9647$ yields $P_{\rm orb}=15.05307\pm0.00005$ d
with uncertainty from a survey- and band-cluster bootstrap. A quadratic
term does not improve the fit significantly when survey and band offsets
are included. The numerical phase reference is
\small
\begin{eqnarray}
\rm HJD_{\rm min} = 5252.813031 + 15.0530704\,E_{\rm orb}.
\end{eqnarray}
\normalsize
Here $E_{\rm orb}$ is the integer orbital cycle count and the epochs are
expressed as $\mathrm{HJD}-2450000$. The extra digits preserve the numerical phase reference, not its measurement precision.

\begin{figure}
\centering
\includegraphics[width=8.5cm]{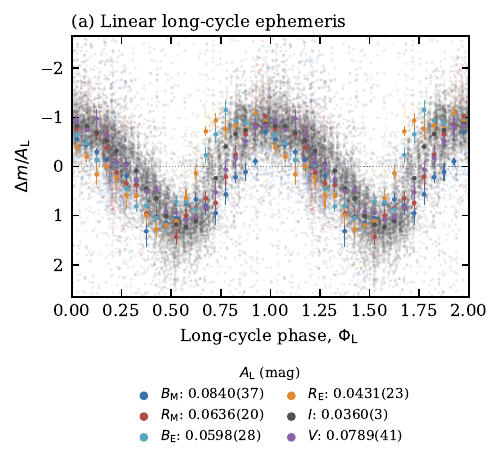}
\includegraphics[width=8.5cm]{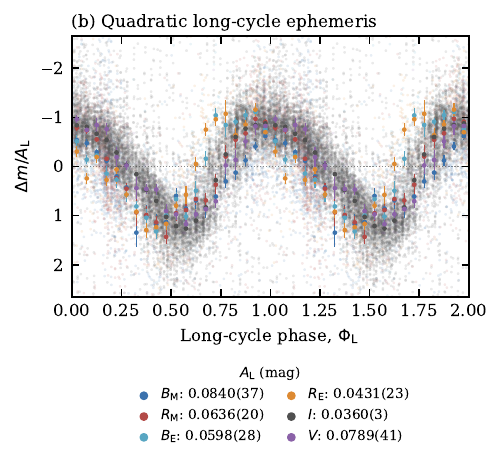}
\caption{Long-cycle phase curve of OGLE-BLG-ECL-275974 after subtraction of
the 15-harmonic orbital representation.  The data are folded with the linear
(upper panel) and quadratic (lower panel) long-cycle ephemeris.  Residuals in
each passband were divided by that passband's independently fitted
semi-amplitude $A_{\rm L}$, whose value is stated in the legend and in the
text; the ordinate therefore shows normalized residual magnitude rather than
absolute photometric amplitude.  For clarity, the phase is shown twice.  The
large symbols are medians in 20 equal long-phase bins, with uncertainties
estimated from the median absolute deviation; the small symbols are the
individual measurements.  Subscripts M and E denote MACHO and EROS;
$I$ and $V$ denote OGLE passbands.  Parentheses in the legend give the
formal uncertainty in the last quoted digits.}
\label{fig:long}
\end{figure}

\begin{figure}
\centering
\includegraphics[width=8.5cm]{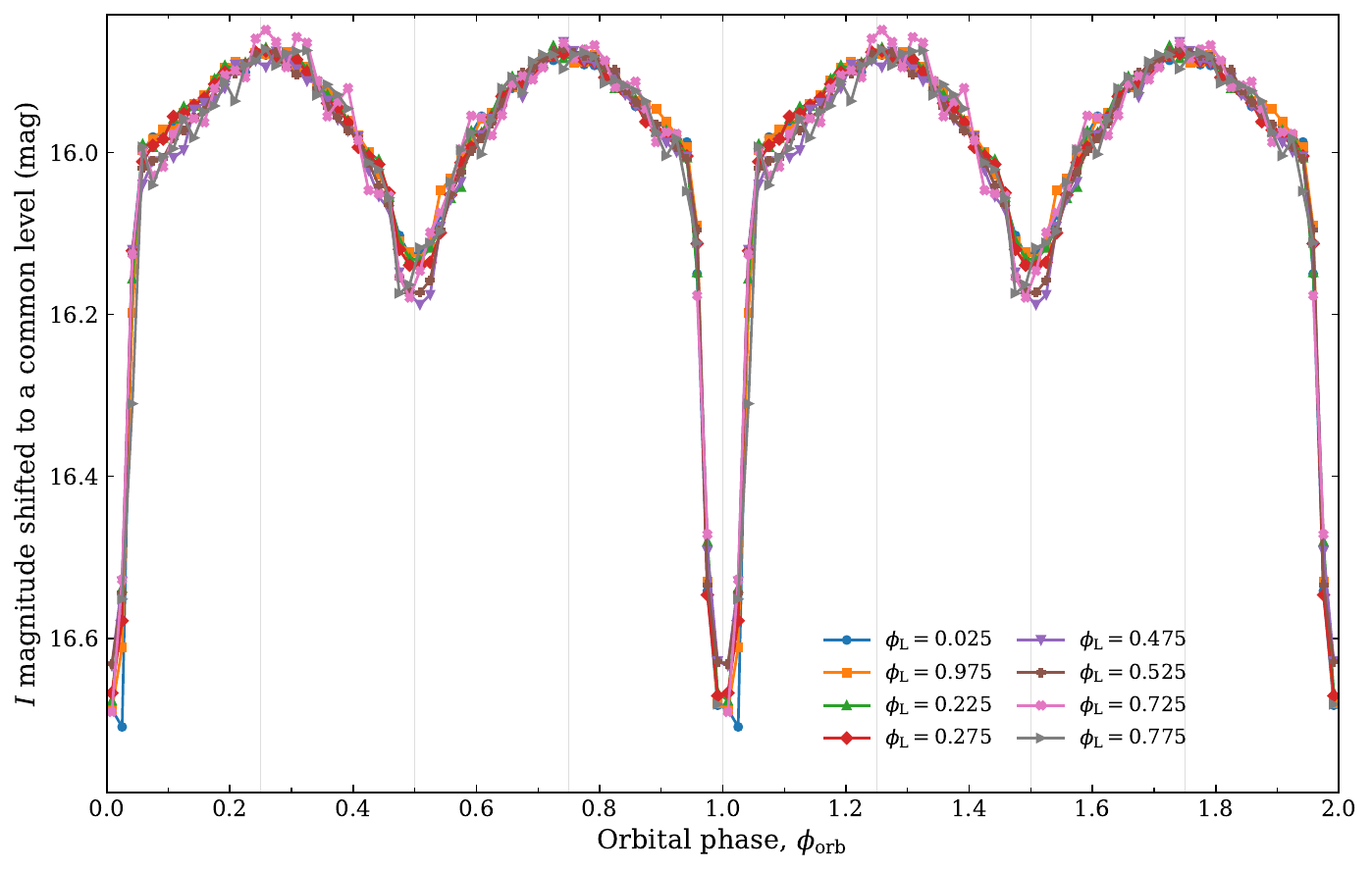}
\caption{Representative OGLE $I$-band orbital profiles from the 20
non-overlapping long-phase sets of Table~\ref{tab:strings}.  Each set first
was reduced to 50 weighted-mean orbital-phase bins for this display.
The eight displayed
profiles have $\Phi_{\rm L}=0.025$, 0.225, 0.275, 0.475, 0.525, 0.725,
0.775, and 0.975 and are repeated over two orbital cycles.  A constant
vertical offset was determined from the inter-eclipse windows
$0.15\leq\phi_{\rm orb}\leq0.35$ and
$0.65\leq\phi_{\rm orb}\leq0.85$.  Connecting lines are visual guides, not
physical fits or spline models.  After removal of the mean level, the orbital
morphology changes only modestly with long phase compared with the more
conspicuous profile changes seen in some other DPVs; the remaining differences
near eclipse are nevertheless relevant to the measured centers.}
\label{fig:folded}
\end{figure}

{ WWZ analysis of the complete OGLE $I$-band series,
exploring periods of 350--620 d, yielded the local 458.0-d ephemeris
in Eq.~\ref{eq:local_long}, retained for the 20 long-phase sets.}
We pursued the analysis considering other datasets.  In each passband, we
simultaneously represented the orbital modulation by a 15-harmonic Fourier
series and the long cycle by a sinusoid with $P_{\rm L}=450\fd34$.  After
subtracting the fitted mean and orbital terms, the residual light curve was
divided by the fitted long-cycle semi-amplitude $A_{\rm L}$.  The resulting
values were $A_{\rm L}=0.0840\pm0.0037$ mag and
$0.0636\pm0.0020$ mag for MACHO $B_{\rm M}$ and $R_{\rm M}$,
$0.0598\pm0.0028$ mag and $0.0431\pm0.0023$ mag for EROS
$B_{\rm E}$ and $R_{\rm E}$, and $0.0789\pm0.0041$ mag and
$0.03604\pm0.00033$ mag for OGLE $V$ and $I$, respectively.  These are formal
least-squares uncertainties scaled by the residual variance; differences in
survey sampling and passband response remain additional systematic effects.
For each trial time $\tau$ and angular
frequency $\omega$, a local weighted sinusoid was fitted using weights
$w_i=\sigma_i^{-2}\exp[-c\omega^2(t_i-\tau)^2]$, with $c=0.0125$.
Each passband semi-amplitude was fitted independently before normalization;
consequently, Fig.~\ref{fig:long} compares the phase and shape of the long
cycle, not its wavelength-dependent absolute amplitude.  The resulting WWZ
map shows a broad ridge of maximum WWZ power in the range
421.2--536.2 d, with a median ridge
period of 456\fd1.  As a complementary check, we
measured individual times of maximum brightness of the long cycle by fitting
local parabolas to the minima of the normalized residual magnitudes of all datasets.  A linear
fit to these maxima gives
\begin{eqnarray}
  \rm T_{\rm max} = 4923.75(2.88) +
  450.34(0.50)\,E_{\rm L} ,
  \label{eq:global_long}
\end{eqnarray}
whereas a quadratic fit gives
\[
 \rm  T_{\rm max} = 4920.37(3.13) +
  449.84(0.53)\,E_{\rm L} +
  0.152(0.055)\,E_{\rm L}^2 .
\]
The latter is marginally preferred, with
$\Delta\mathrm{BIC}=4.96$ relative to the linear ephemeris
(Fig.~\ref{fig:long}).  The orbital light-curve shape
changes with long-cycle phase, especially during eclipses
(Fig.~\ref{fig:folded}).

\subsection{Local OGLE phase conventions}
\label{sec:long_phase_bins}

{For the phase-resolved OGLE analysis, we retained the OGLE-only
ephemeris of long-cycle maximum introduced above,}
\begin{equation}
T_{\rm L}=2454894.54785+458.0\,E_{\rm L},
\label{eq:local_long}
\end{equation}
and defined
\begin{equation}
\Phi_{\rm L}(t)=
\operatorname{frac}\left[
\frac{t-2454894.54785}{458.0}
\right].
\label{eq:long_phase}
\end{equation}

The 10198 OGLE $I$-band measurements were assigned uniquely
to 20 non-overlapping long-phase bins,
\begin{equation}
\frac{k}{20}\leq\Phi_{\rm L}<\frac{k+1}{20},
\qquad k=0,\ldots,19,
\end{equation}
with bin centers
\begin{equation}
\Phi_{{\rm L},k}=\frac{k+1/2}{20}
=0.025,0.075,\ldots,0.975.
\end{equation}
Each bin therefore has width $\Delta\Phi_{\rm L}=0.05$ and
combines observations from all available long cycles falling
within the corresponding phase interval. The observations in
each bin were folded with the local OGLE orbital ephemeris,
$T_{\rm min,OGLE}=2455252.964700+15.0531560\,E$, to construct
20 phase-resolved orbital light curves. Their numbers of
measurements are listed in Table~\ref{tab:strings}.
Table~\ref{tab:model_assumptions} distinguishes the synthetic tests
subsequently applied to these phase-resolved data.

The 458-d ephemeris is used only as the local phase reference
for the OGLE-resolved analysis. It is distinct from the global
$450.3$-d period obtained from the complete multi-survey
baseline. The bin assignments and bin centers were kept fixed
in all subsequent light-curve, eclipse-timing, and forward-model
comparisons.

\section{Eclipse measurements over the long cycle}\label{sec:measurements}

\subsection{Eclipse-center measurements}
\label{sec:eclipse_timing_method}

We measured the orbital phases of the primary and secondary minima in the 20 OGLE $I$-band light curves grouped by long-cycle phase. For each eclipse, the local phase was defined as
\begin{equation}
\Delta\phi = \left[(\phi_{\rm orb}-\phi_0+0.5)\bmod 1\right]-0.5,
\end{equation}
with $\phi_0=0$ for the primary eclipse and $\phi_0=0.5$ for the secondary one.
We fitted the measured magnitudes within $|\Delta\phi|\leq0.04$ and 0.07,
respectively, using weights equal to the inverse photometric variances.
Writing the fitted parabola as $m=u\Delta\phi^2+v\Delta\phi+w$, its vertex
is at $\Delta\phi_{\rm min}=-v/(2u)$. In magnitudes, minimum light is a
maximum of $m$, so a valid eclipse-core fit has $u<0$ and a vertex inside
the fitted interval. This vertex, added to $\phi_0$, defines the measured
photometric eclipse center; it need not be the stellar conjunction. Its
formal error follows by propagating the covariance of $u$ and $v$.
This local-parabola approach and the distinction from whole-profile
template shifts are discussed by \citet{MennickentSubmitted2026}.
The long-cycle behavior of the minima was described with
\begin{equation}
y(\phi_{\rm L})=c+a\sin(2\pi\phi_{\rm L})+b\cos(2\pi\phi_{\rm L}),
\end{equation}
where $y$ is the eclipse-center $O-C$ displacement in orbital cycles,
$\phi_{\rm L}$ is long-cycle phase, $c$ is a constant offset, and $a$ and $b$
are the first-harmonic coefficients.  Its semi-amplitude is
$A_{\rm min,j}=\sqrt{a_j^2+b_j^2}$, where $j=1$ and 2 denote the primary
and secondary eclipses. Thus $A_{\rm min,1}$ and $A_{\rm min,2}$ measure the
long-cycle semi-amplitudes of their center displacements, in orbital cycles.

\begin{figure}
\scalebox{1}[1]{\includegraphics[angle=0,width=8.5cm]{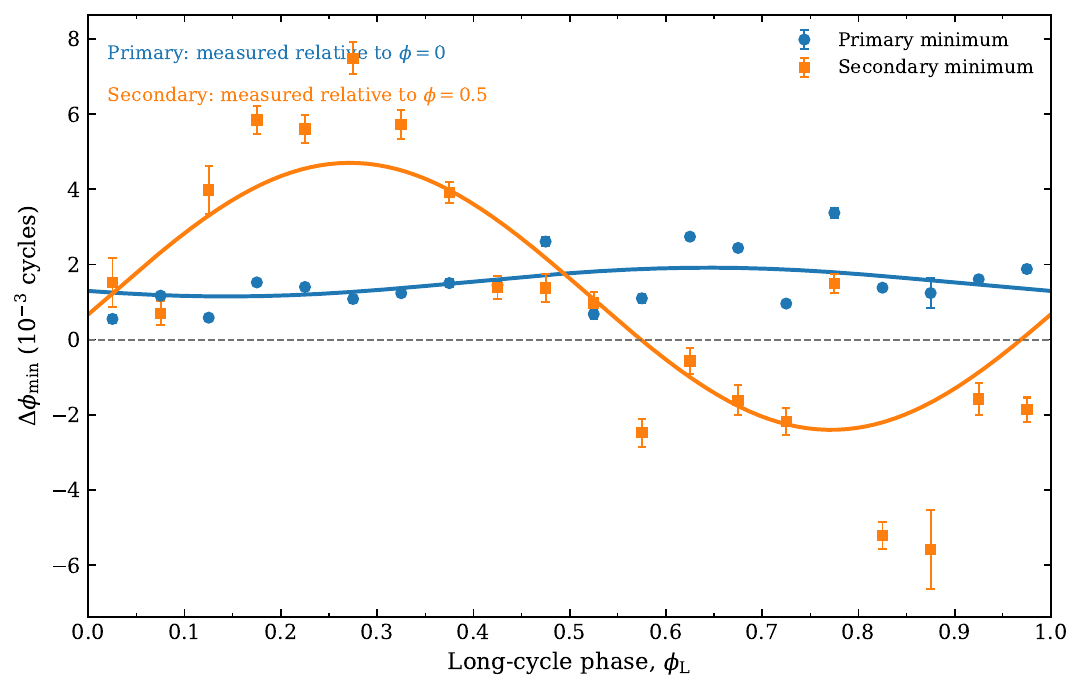}}
\caption{Displacements, in orbital cycles,  of the eclipse centers as a function of long-cycle phase. Error bars were estimated from the covariance matrix of the weighted quadratic fit to the eclipse core. Solid curves show the best-fitting first-order sinusoidal models. }
\label{fig:minima}
\end{figure}

The first-harmonic semi-amplitudes of the quadratic minimum
displacements are $A_{\rm min,1}=(3.83\pm0.27)\times10^{-4}$ and
$A_{\rm min,2}=(3.55\pm0.11)\times10^{-3}$ orbital cycles. We denote
these observed quantities by $A_{\rm min,j,obs}$. Relative to a constant
center, the first harmonics improve $\chi^2$ by 194.95 and 975.60,
respectively, for two additional coefficients. Their reduced $\chi^2$
values (45.54 and 32.05 for 17 degrees of freedom) show that the formal
errors do not capture the observed scatter. The measured secondary
modulation is about 9.3 times larger (Fig.~\ref{fig:minima}).

\subsection{Eclipse-profile decomposition}

A timing estimator can respond to a changing profile even if the conjunction
does not move. The methodological distinction between a local minimum and
a whole-profile translation is also developed by
\citet{MennickentSubmitted2026}. We therefore decomposed each observed eclipse profile as
\begin{equation}
 m(x,\Phi_{\rm L})=c+\alpha T(x)+q_DD(x)+q_OO_\perp(x)+q_WW_\perp(x),
\label{eq:profile_modes}
\end{equation}
where $x$ is orbital phase relative to the corresponding conjunction,
$T$ is the mean template, $D=dT/dx$, $O_\perp$ is an odd mode orthogonal to
$\{1,T,D\}$, and $W_\perp$ is an even width/depth mode.  The derivative-like
equivalent translation is $\delta\phi_D=-q_D/\alpha$.  Fits use Huber
iteratively reweighted least squares, a long-phase kernel width of 0.075, and
250 long-cycle block bootstraps.

\begin{figure}
\centering
\includegraphics[width=\columnwidth]{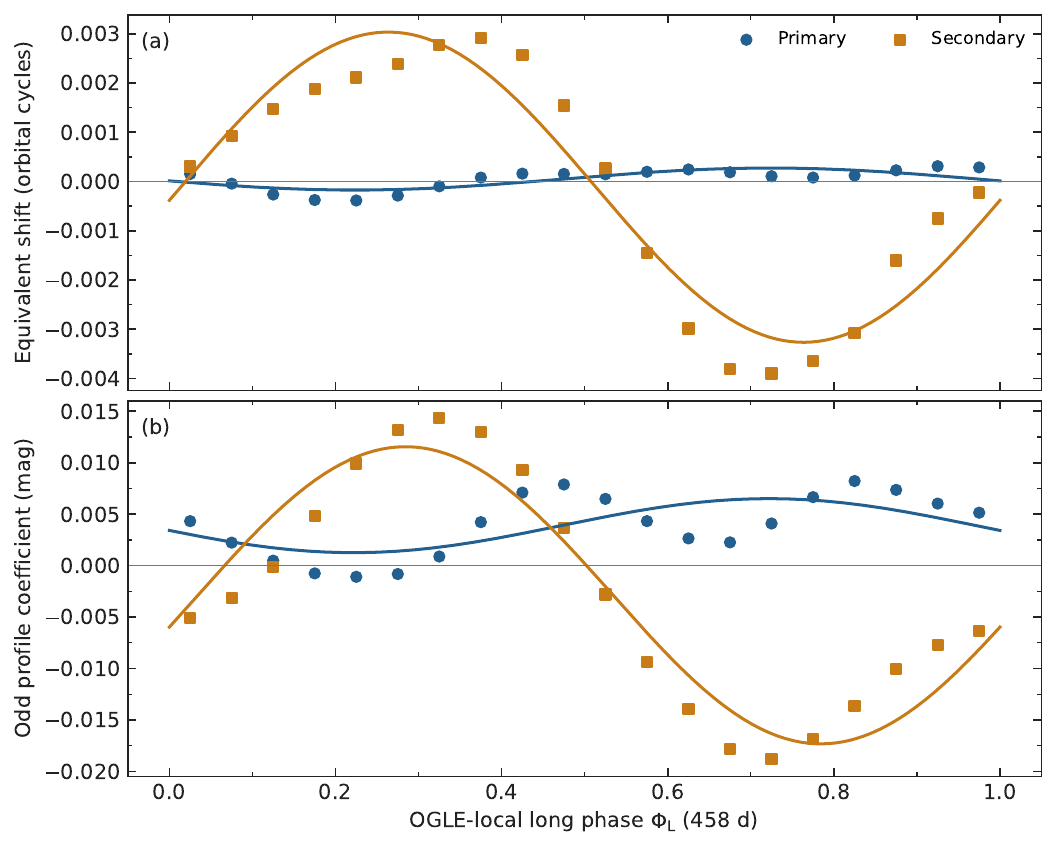}
\caption{Empirical decomposition of the 20 OGLE eclipse profiles.
{ Up: derivative-equivalent shifts $-q_D/\alpha$;
down: odd non-translation coefficients $q_O$, using the coefficients
listed in Table~\ref{tab:observed_modes}.} Points
are robust fits and curves first harmonics. The secondary ingress--egress
asymmetry and center displacement reach their maxima at nearly the same
long-cycle phase, linking morphology and the measured center.}
\label{fig:profile_modes}
\end{figure}

The empirical profile decomposition described by Eq.~\ref{eq:profile_modes} provides a model-independent constraint on
what the forward calculation must reproduce.  Here $A_{D,j}$ denotes the first-harmonic semi-amplitude of the profile shift inferred from the derivative component for eclipse $j$ and should not be confused with $A_{\rm min,j}$, measured from the
quadratic physical minimum.  We obtain $A_{D,2}=0.00315$ cycles for the
secondary eclipse and $A_{D,1}=0.000224$ cycles for the primary.  Thus
$A_{D,2}/A_{\rm min,2}=0.887$, whereas
$A_{D,1}/A_{\rm min,1}=0.584$.  The
secondary value is robust in the long-cycle block bootstrap, whereas the
primary value is not.  The secondary profile also contains an independent odd
mode with semi-amplitude 0.014442 mag; its maximum occurs at
$\Phi_{\rm L}=0.2843$, only 0.0208 cycles after the derivative-mode maximum.
The strong correlation of the two secondary coefficients shows that a varying
ingress--egress asymmetry contributes directly to its measured timing.  The
dominant primary variation is instead a depth mode with maximum near
$\Phi_{\rm L}=0$, consistent with the primary timing being controlled mainly
by the disk and its localized emission.  The resulting derivative and odd-mode
curves are shown in Fig.~\ref{fig:profile_modes}.

\subsection{Fixed-orbital-phase photometry}

At each long-phase center, we evaluated a local quadratic at the fixed
orbital phase, not at its vertex. Orbital half-windows were 0.04 cycles
at eclipse and 0.06 at quadrature; the circular Gaussian long-phase
width was 0.075 cycles and the magnitude weights included a 0.02-mag
error floor. At orbital phases 0, 0.25, and 0.5 the observed OGLE $I$ first-harmonic
semi-amplitudes over the long cycle are $3.25\pm1.92$, $25.97\pm0.85$, and
$49.15\pm1.59$ mmag, respectively. Tables~\ref{tab:observed_minima} and
\ref{tab:observed_modes} give the measurements at the 20 long-phase centers.
The fixed-phase photometry and profile coefficients use overlapping
weights; the quadratic minima use disjoint long-phase bins.

\section{Phase-resolved coplanar Roche solutions}\label{sec:coplanar}

\subsection{Roche geometry and impact luminosity}
\label{sec:roche_fits}

The Roche inversion model of \citet{Djurasevic1992a,Djurasevic1992b,Djurasevic1996} fits
the 20 observed orbital profiles with a coplanar disk; it is distinct from
the synthetic timing experiments in Sect.~\ref{sec:synthetic}. Indices 1 and 2 denote gainer
and donor, $q=M_2/M_1$, and $i$ is measured from the orbital angular-momentum
vector to the line of sight. The reference temperatures $T_j$, dimensionless
potentials $\Omega_j$, and rotation factors $f_j=P_{\rm orb}/P_{{\rm rot},j}$
specify the stars. Both rotate synchronously. The donor fills its critical
surface: at $q=0.26$, $\Omega_2=\Omega_{L_1}=2.3761$; the adopted gainer
radius $R_1/a=0.07786$ gives $\Omega_1=13.1067$ in the same normalization.

The opaque thick disk emits local Planck intensities and occults both stars.
Its radius is $F_d=R_d/R_{yc}$, where $R_{yc}$ is the gainer's critical
Roche radius perpendicular to the line of centers. Central and outer
half-thicknesses $d_c,d_e$ describe its photosphere. All 20 fits yielded
$d_e<d_c$, not an imposed constraint or a prediction for the gas pressure
scale height. The outer temperature $T_d$ and exponent $a_T$ define
$T(r)=T_d(R_d/r)^{a_T}$. The inner surface can consequently be cooler than
$T_1$; this effective continuum temperature and its discontinuity are
limitations of the surface prescription, not resolved gas temperatures.

Hot (hs) and bright (bs) regions span the rim's full height, with longitudes
$\lambda$, angular extents $\theta$, and factors $A_{hs,bs}=T_{hs,bs}/T_d$.
The hot-region emission direction is offset from the outward normal by
$\theta_{\rm rad}$. Stream-impact association is motivated by \citet{Bisikalo1998,Bisikalo1999,Bisikalo2003}, but the fitted longitude is not fixed to a ballistic
impact angle. Nelder--Mead or Marquardt--Levenberg minimization of
$\sum(O-C)^2$, with independent constraints and a $q$-search, reduces
degeneracies \citep{Press1992,Marquardt1963,2005Ap&SS.296..221T}.

Gravity-darkening exponents are $\beta_{\rm gd,1}=0.25$ and
$\beta_{\rm gd,2}=0.08$; the subscript gd distinguishes them from disk tilt.
The radiative coefficient follows \citet{1924MNRAS..84..702V}; bolometric
albedos are $A_1=1$, $A_2=0.5$. Four-coefficient limb darkening
\citep{2000A&A...363.1081C} is interpolated in local $T_{\rm eff}$ and
$\log g$ at each iteration and also applied to the disk
\citep{2010MNRAS.409..329D}. Stellar and disk continuum intensities are
Planck functions, not line-blanketed atmosphere intensities.

Irradiation uses approximate bolometric reflection of gainer light.
Donor irradiation by the disk and hot region is not treated in detail
\citep{MennickentDjurasevic2013}, and prescribed $T(r)$ does not separately
calculate disk heating by the stars. Occultation along the observer's line of sight does not specify which
parts of the donor are irradiated by the gainer. Frequency-dependent transfer, detailed irradiation shadowing,
horizontal heat transport, winds, jets, halo/chromosphere, stream emission,
and overflow are omitted. A flared $d_e>d_c$ photosphere would change
occultation and irradiation but was neither favored by these fits nor tested
in the precession grid. These failures concern the specific disk configurations tested here, 
whose half-height decreases outward. 
They do not rule out other vertical geometries, such as disks that thicken toward the outer rim.

Following \citet{2021A&A...653A..89M}, we estimate the bolometric
hot-region luminosity as $L_{\rm hs}\simeq \sigma(A_{\rm hs}T_{\rm disk})^4
d_e R_{\rm disk}\theta_{\rm hs}$, up to a constant geometric factor.
The rim arc length $R_{\rm disk}\theta_{\rm hs}$, with $\theta_{\rm hs}$ in
radians, supplies one radius factor in the emitting area. The impact
prescription gives $L_{\rm hs}=\eta\tau GM_1|\dot M_2|/R_{\rm disk}$, where
{ $\eta$ and $\tau$ are dimensionless corrections for
oblique impact and infall from $L_1$ rather than infinity, respectively.}
At fixed $M_1$, $\eta$, and $\tau$, elimination of $L_{\rm hs}$
gives
\begin{equation}
\label{mdot}
 \frac{|\dot{M}_{2,f}|}{|\dot{M}_{2,i}|}=
 \frac{R_{{\rm disk},f}^{2}(A_{{\rm hs},f}T_{{\rm disk},f})^4
 d_{e,f}\theta_{{\rm hs},f}}
 {R_{{\rm disk},i}^{2}(A_{{\rm hs},i}T_{{\rm disk},i})^4
 d_{e,i}\theta_{{\rm hs},i}}.
\end{equation}
The second radius factor is from the conversion of luminosity to
mass-transfer rate, not from an emitting volume.
{ The bolometric estimate uses the fitted hot-region
parameters, not a fixed scaling of the observed $I$-band flux
(Appendix~\ref{app:bolometric_proxy}).}

\subsection{The mass ratio}

The adopted stellar and orbital parameters are summarized in
Table~\ref{tab:system}.
\begin{table}
\centering
\caption{Summary of stellar and orbital parameters and their
adopted or propagated uncertainties.}
\label{tab:system}
\begin{tabular}{l c l c}
\hline
\hline
Parameter & Value & Parameter & Value \\
\hline
$M_1\ (M_\odot)$
    & $2.91 \pm 0.35$
    & $\log g_1$
    & $3.92 \pm 0.12$ \\

$M_2\ (M_\odot)$
    & $0.76 \pm 0.15$
    & $\log g_2$
    & $2.26 \pm 0.05$ \\

$R_1\ (R_\odot)$
    & $3.08 \pm 0.37$
    & $P_{\rm orb}\ (\mathrm{d})$
    & $15\fd05307(5)$ \\

$R_2\ (R_\odot)$
    & $10.70 \pm 0.70$
    & $a_{\rm orb}\ (R_\odot)$
    & $39.56 \pm 1.64$ \\

$T_1\ (\mathrm{K})$
    & $10200 \pm 612$
    & $i\ (^\circ)$
    & $83\ \mathrm{(adopted)}$ \\

$T_2\ (\mathrm{K})$
    & $4100 \pm 240$
    & &
    \\
\hline
\end{tabular}

\tablefoot{Indices 1 and 2 refer to the hot gainer and cool
Roche-lobe-filling donor, respectively. The absolute mass scale is
based on an adopted stellar calibration and is not dynamically
measured.  $R_2$ is the volume-equivalent radius of the Roche-lobe-filling
donor; $R_1$ is the effective radius adopted for the gainer.  The temperatures
are reference effective-temperature parameters, not averages of the local
temperatures over the distorted and irradiated stellar surfaces.  Local donor
temperatures vary through gravity darkening and irradiation.  $T_1$ follows
the adopted stellar calibration, and $T_2$ follows the dereddened color
calibration described in Sect.~\ref{sec:donor_temperature}. The adopted and
propagated uncertainties are described in Appendix~\ref{app:errors}:
$\sigma_{M_2}$ follows from $M_2=qM_1$, and the errors in $a$ and $R_2$
include their shared dependence on $q$. The reported 0.05-dex uncertainty in
$\log g_2$ is a conservative assignment, larger than the propagated 0.028 dex,
not a quantified systematic-error estimate. The adopted 240-K donor
temperature allowance is twice the 120-K color-calibration estimate; these
heterogeneous error assignments are not a uniform set of confidence intervals.

}
\end{table}

Without spectroscopy, a photometric $q$-search constrains the mass ratio,
especially for total eclipses \citep{2005Ap&SS.296..221T}, although its
uncertainties may be underestimated.

We searched $q=M_2/M_1$ using dataset 1 (Table~\ref{tab:strings}), with 541
measurements centered at $\Phi_{\rm L}=0.025$. Near long-cycle maximum,
this cleanly sampled profile minimizes gainer attenuation and reduces the
covariance between $q$ and disk obscuration.

\begin{figure}[!h]
\centering
\includegraphics[width=8.5cm]{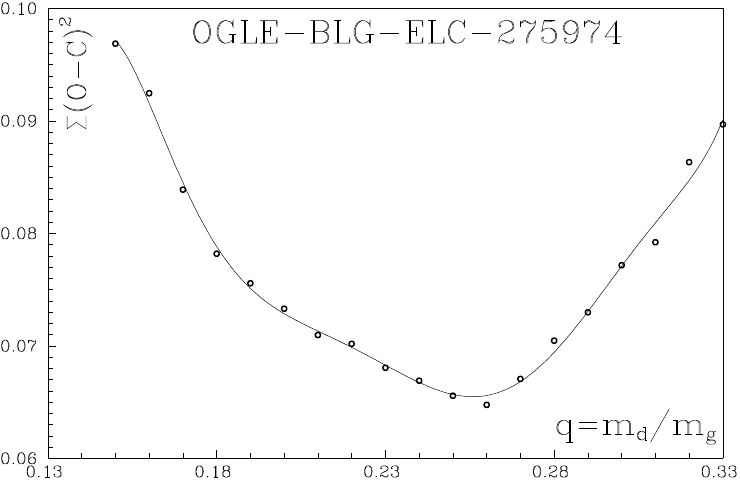}
\caption{Merit function versus mass ratio.}
\label{fig:qsearch}
\end{figure}

Searching $q=0.15$--$0.33$ with variable steps, typically 0.01, gives
$q=0.26\pm0.04$; the uncertainty was estimated visually from the fit
statistic (Fig.~\ref{fig:qsearch}). This agrees with the DPV mean
$0.23\pm0.05$, where 0.05 is the population standard deviation
\citep{Mennickent2016}. The fits depend sensitively on inclination,
with the best solution near $83^\circ$.

\subsection{Reddening correction and donor temperature}
\label{sec:donor_temperature}

The nearest OGLE-III extinction-map entry \citep{Nataf2013} gives
$E(V-I_C)=0.973$ and differential-reddening dispersion
$S_{E(V-I_C)}=0.0468$. With primary-eclipse color
$(V-I_C)=2.582\pm0.003$, where $V$ and $I_C$ are Johnson and Cousins,
the dereddened value is $(V-I_C)_0=1.609$; the subscript 0 denotes
reddening correction, not orbital phase zero. Taking the local dispersion
as an approximate reddening uncertainty gives 0.047 mag in quadrature,
dominated by spatial extinction variability rather than measurement error.
We use $(V-I_C)_0=1.61\pm0.05$.

The giant calibration of \citet{1999A&AS..140..261A} uses Johnson colors.
\citeauthor{1983PASP...95..782F}'s (\citeyear{1983PASP...95..782F}) red-star transformation,
$(V-I)_J=0.723+0.486(V-I_C)+0.215(V-I_C)^2$ for $(V-I_C)>1.5$,
gives 2.06 with propagated uncertainty approximately 0.06 mag.
Adding an adopted 0.03-mag transformation allowance gives
$(V-I)_J=2.06\pm0.07$. At assumed $[{\rm Fe/H}]=0$, the giant calibration
gives a temperature near $4.0\times10^3$ K; we adopt
$T_2=4100\pm240$ K, consistent with a late-K giant.
The adopted allowance is twice the 120-K estimate from propagation and
calibration scatter, not a uniformly calibrated confidence interval.
The measured color is that of the system at primary eclipse, not isolated
donor light. Subtracting a bluer contaminant in flux makes the donor redder
and lowers the inferred $T_2$; subtracting a redder contribution has the
opposite effect. We do not apply a donor-only correction without a
reliable decomposition in both bands.

\subsection{Long-cycle light-curve solutions}\label{sec:original_roche_timings}

We modeled the 20 phase-resolved OGLE $I$-band light curves
defined in Sect.~\ref{sec:long_phase_bins}. 
Stellar and orbital parameters were fixed across all 20 datasets while disk
properties varied (Table~\ref{tab:LCresults}). Figures~\ref{fig:LC1}
and \ref{fig:LC2} show generally good agreement with the orbital profiles,
including eclipse depths, widths, and the approximately flat primary bottom,
although local residuals remain.
We represented each physical parameter with a second-order Fourier series
over long phase, adopting its residual standard deviation corrected for
the fitted coefficients as a representative uncertainty.

Measuring the 20 output curves of the Djura\v{s}evi\'c program itself,
not the M0--M5 models described in Section 6, with the observed quadratic windows, OGLE phases, and weights
gives $A_{\rm min,1}=0.350\times10^{-3}$ and
$A_{\rm min,2}=0.211\times10^{-3}$ orbital cycles: 91.5\% and 5.9\%
of the observed semi-amplitudes, without phase shifts or amplitude rescaling.
The primary agreement is sampling-dependent (Appendix~\ref{app:additional});
these original coplanar fits do not reproduce the dominant secondary
modulation. As fits to the same observations, they provide a descriptive
test, not an independent prediction of the long-cycle mechanism.

\begin{figure}
\centering
\includegraphics[width=8.5cm]{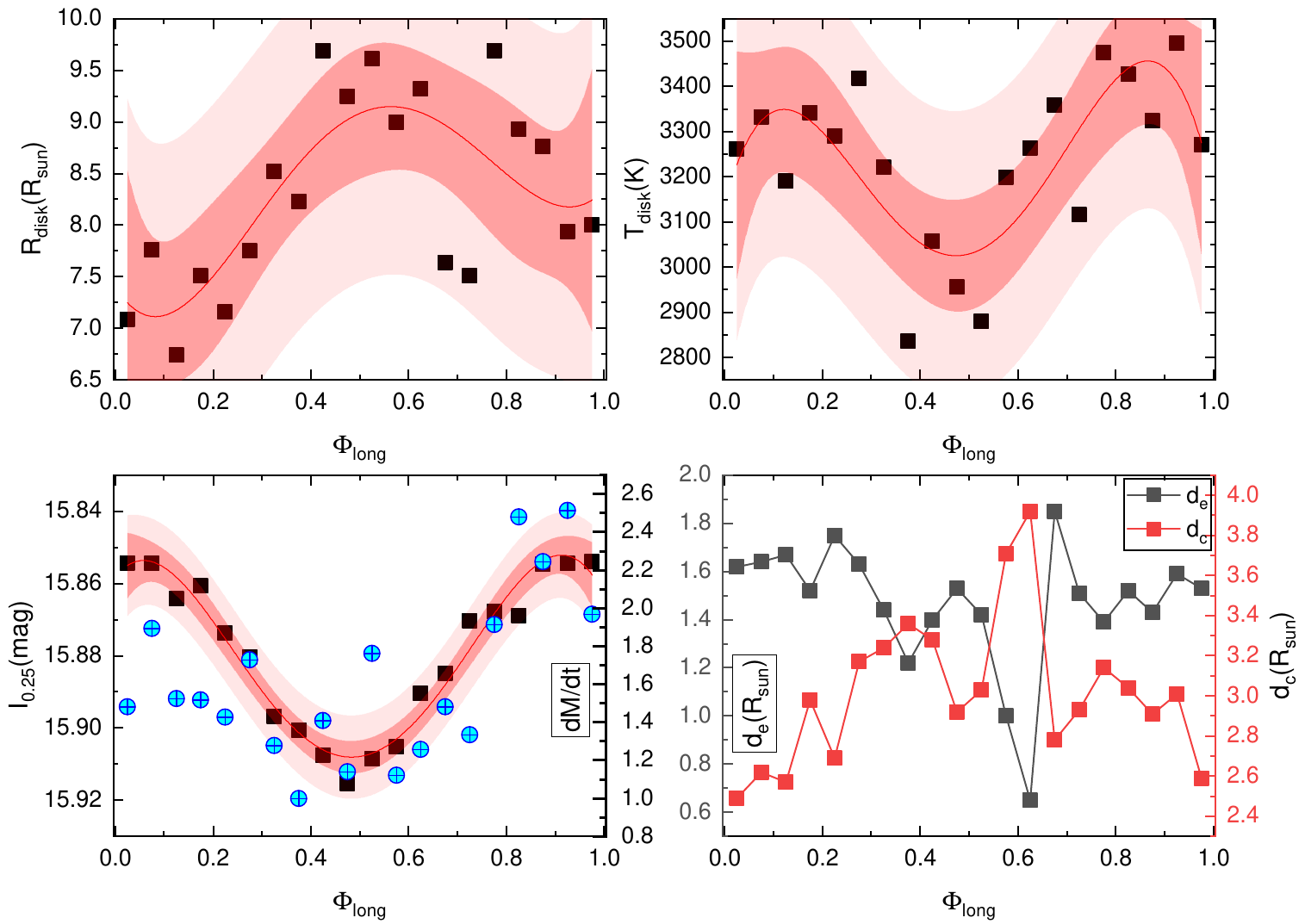}
\caption{Disk radius, temperature, and thickness, together with the modeled intensity at orbital phase 0.25 and the normalized mass-transfer-rate indicator (blue symbols), as functions of long-cycle phase. Sixth-order polynomial representations and their 95\% confidence bands are shown as descriptive smooth trends.}
\label{fig:mosaico}
\end{figure}

The relative mass-transfer proxy of Eq.~\ref{mdot}, normalized to its minimum
in dataset 8 (Table~\ref{tab:strings}), has mean 1.62, standard deviation
0.43, and range 1.00--2.51. Its typical uncertainty is about 15\%, estimated
with the same method as the other parameters. Figure~\ref{fig:mosaico}
shows its long-phase dependence together with disk parameters and modeled
phase-0.25 intensity.

\newcommand{\datasettable}{
\begin{table}[!ht]
\caption{Datasets used in this paper.}
\label{tab:strings}
\centering
\begin{tabular}{l r r c  r r }
\hline
\hline
set&N & I$_{0.25}$ &$\Delta$I$_{0.25}$ (mag)  &$\Phi_{\rm{L}}$ & $\dot{M}$ \\
\hline
1&	541&	15.854&	0.000&	0.025&	1.482\\
2&	613&	15.854&	0.000&	0.075&	1.895\\
3&	446&	15.864&	0.010&	0.125&	1.524\\
4&	502&	15.861&	0.007&	0.175&	1.517\\
5&	568&	15.874&	0.020&	0.225&	1.426\\
6&	586&	15.880&	0.026&	0.275&	1.729\\
7&	499&	15.897&	0.043&	0.325&	1.279\\
8&	572&	15.901&	0.052&	0.375&	1.000\\
9&	560&	15.908&	0.054&	0.425&	1.410\\
10&	489&	15.915&	0.061&	0.475&	1.141\\
11&	412&	15.909&	0.055&	0.525&	1.762\\
12&	420&	15.905&	0.051&	0.575&	1.122\\
13&	392&	15.890&	0.036&	0.625&	1.257\\
14&	490&	15.885&	0.031&	0.675&	1.482\\
15&	502&	15.870&	0.016&	0.725&	1.334\\
16&	578&	15.868&	0.014&	0.775&	1.915\\
17&	549&	15.869&	0.015&	0.825&	2.481\\
18&	435&	15.855&	0.001&	0.875&	2.245\\
19&	537&	15.854&	0.000&	0.925&	2.513\\
20&	507&	15.854&	0.000&	0.975&	1.969\\
\hline      
\end{tabular}
\tablefoot{$N$ is the number of OGLE $I$-band measurements assigned uniquely
to the non-overlapping long-phase set.  $I_{0.25}$ is the magnitude from the phase-resolved coplanar Roche fit at
orbital phase 0.25, and $\Delta I_{0.25}$ is its difference from the brightest
modeled value among the 20 sets.  $\Phi_{\rm L}$ is the center of the
long-phase interval.  The final column is the dimensionless mass-transfer
proxy of Eq.~\ref{mdot}, normalized to set 8; its typical uncertainty is
approximately 15\%.}
\end{table}

}

\section{Synthetic tests of eclipse-center changes}\label{sec:synthetic}

\subsection{Common assumptions and numerical measurements}

The separate synthetic calculation tests mechanisms rather than replacing
the phase-resolved coplanar fits. It asks whether prescribed orientation or
brightness changes generate the observed center displacements under the
same parabolic timing procedure, without refitting the 20 profiles or
redetermining stellar or disk parameters. It treats mutual occultations
of a synchronous Roche-filling donor, spherical gainer, disk faces and rim,
and localized emission in a common observer frame. Synthetic centers are
parabolic vertices from finely sampled intervals around each minimum,
rather than the wider observational windows of Sect.~\ref{sec:eclipse_timing_method}.
Table~\ref{tab:model_assumptions} summarizes models M0--M5.

The donor has a reference temperature of 4100 K, derived from the color
analysis in Sect.~\ref{sec:donor_temperature}, and follows the four-coefficient
limb-darkening law
\begin{equation}
 \frac{I(\mu)}{I(1)}=1-\sum_{k=1}^{4}a_k\left(1-\mu^{k/2}\right),
\end{equation}
where $I(\mu)$ is the specific intensity and $\mu$ is the cosine of the angle
between the local surface normal and the line of sight.  We use
$a_k=(1.127447,-1.614834,2.104946,-0.772202)$ for the adopted
Cousins-$I$ proxy. The gainer has $R_1=3.08\,R_\odot$ and $T_1=10200$ K,
adopted from the scale calibration and light-curve solution described in
Sect.~\ref{sec:coplanar}. The diagnostic calculations use blackbody intensities for
both stars and for the disk faces, rim, and localized emitting regions; gravity darkening,
reflection, and gainer limb darkening are disabled unless stated otherwise.
This simplified radiative treatment is adequate for testing geometrical signs
and timing scales, but it is not assumed to provide an absolute photometric
solution.

We use a right-handed binary frame centered on the gainer: the $x$ axis points
from the gainer to the donor at orbital phase zero, the $z$ axis is parallel to
the orbital angular momentum, and $y$ completes the triad in the direction of
orbital motion.  For disk tilt $\beta$ and normalized $\Phi_{\rm L}$, the disk
normal is
\begin{equation}
 \hat{\boldsymbol n}_{\rm d}=
 \left(\sin\beta\cos\Omega,\,\sin\beta\sin\Omega,\,\cos\beta\right),
 \qquad \Omega=\Omega_0-2\pi\Phi_{\rm L},
\label{eq:disk_normal}
\end{equation}
where $\Omega$ is the azimuth of the disk normal projected onto the orbital
plane, measured from the
$+x$ axis toward $+y$, and $\Omega_0$ is its value at $\Phi_{\rm L}=0$; the
minus sign denotes retrograde precession.  Hereafter $\beta$ denotes only the
disk tilt.  The node phase is a shared nuisance parameter determined from the
two eclipse-displacement curves.  The adopted values are
$\Omega_0=259.52^\circ$, $327.31^\circ$, and $327.18^\circ$ for
$\beta=1.0^\circ$, $3.5^\circ$, and $6.5^\circ$, respectively.  The first
rigid-disk test uses a diagnostic mean-sized disk with
$R_{\rm in}=3.08\,R_\odot$,
$R_{\rm out}=8.31\,R_\odot$, and mean rim/central thickness
$H=(d_e+d_c)/2=2.245\,R_\odot$, for
$\beta=1.0^\circ$, $3.5^\circ$, and $6.5^\circ$. Its faces and rim have a
uniform diagnostic temperature of 6718 K, not the mean fitted outer-rim
temperature of 3236 K in Table~\ref{tab:LCresults}. It therefore does not
reproduce the thermal structure of the Roche solutions. M0 is the static synthetic control, not a phase-resolved Roche fit.

The three values of $\beta$ were not inferred from the data.  They sample the
small-tilt regime compatible with the high orbital inclination and the
predominantly single-wave long-cycle morphology; $\beta=6.5^\circ$ lies close
to the boundary $i+\beta=90^\circ$ in the adopted axisymmetric projection
model.  They are therefore illustrative trial values rather than measurements of the disk tilt. The absence of a double hump long-cycle requires a small
tilt and a modest change in the total projected disk
area, according to the ring approximation by \citet{2026ApJ..1000..130J}.

We compare model and data at the same normalized phases of the local
458-d clock, distinct from the global period.

The orbital phase spacing near each modeled eclipse is
$2.5\times10^{-4}$, followed by a local quadratic refinement.  Numerical
convergence, profile convexity, and an interior minimum are required before a
timing is accepted.  The formal covariance errors of the observed minima do not include a complete systematic noise model, so $\chi^2$ values are used only to quantify model--data mismatch, not as posterior probabilities for the physical models.

\subsection{Static control M0 and rigid precession M1}\label{sec:m1}

We find that the static-coplanar disk control produces no cyclic timing signal, as required.  A
constant asymmetric rim region can offset a minimum, but it cannot generate a
long-cycle modulation unless its geometry or brightness changes.  The rigid
tilted-disk calculations do produce periodic shifts, establishing the causal
possibility that nodal orientation affects a photometric minimum.  They fail,
however, in the relative response: $A_{\rm min,2}/A_{\rm min,1}=0.40$--0.48 for
$\beta=1^\circ$--$6.5^\circ$, instead of the observed ratio 9.28.  The least discrepant rigid
case, $\beta=1^\circ$, has $\chi^2_\nu=66.8$ for 37 degrees of freedom and
recovers only 3.5\% of the observed secondary semi-amplitude.  The complete
rigid-grid timing comparison is shown in Fig.~\ref{fig:precession_comparison},
with the numerical results in Table~\ref{tab:precession_results}.

\begin{figure*}
\centering
\includegraphics[width=0.92\textwidth]{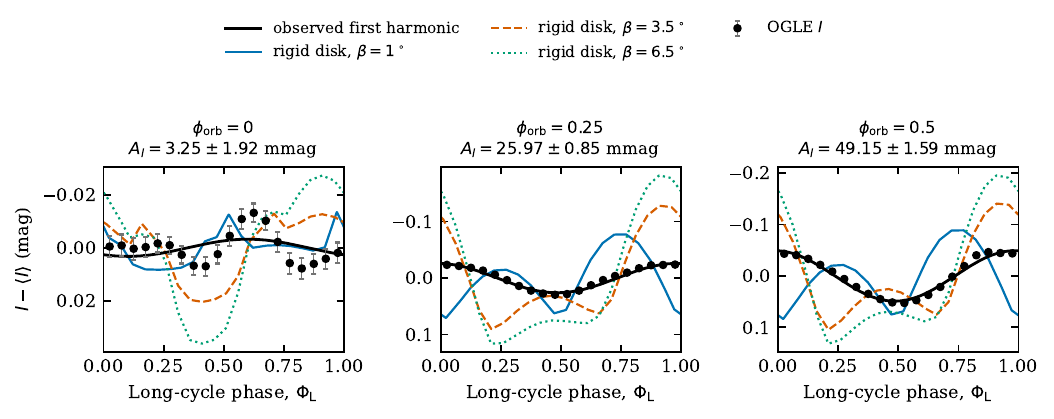}
\caption{Observed and M1 predicted OGLE $I$-band variation with long-cycle phase
at fixed orbital phases 0, 0.25, and 0.5.  Black points are the measurements
at the 20 long-phase centers, black curves are their weighted
first harmonics, and colored curves are the rigid-precession calculations for
the indicated tilts.  Every series has its own mean removed.  The model node
phases are those determined from the joint eclipse-displacement comparison;
no photometric phase shift or amplitude rescaling was applied.  The annotated
$A_I$ values are the observed first-harmonic semi-amplitudes.}
\label{fig:precession_photometry}
\end{figure*}

The M1 calculations also fail a separate photometric test
(Fig.~\ref{fig:precession_photometry}).  At fixed orbital phases 0, 0.25, and
0.5, the observed first-harmonic semi-amplitudes are
$3.25\pm1.92$, $25.97\pm0.85$, and $49.15\pm1.59$ mmag, respectively.  The
rigid models were shifted only by the node phases inferred from the eclipse
displacements; no photometric phase or amplitude was fitted. The different initial
azimuths change the phase of the curves, not their full-cycle ranges
at fixed tilt.  Their
peak-to-peak ranges increase from 0.0219--0.1728 mag at
$\beta=1^\circ$ to 0.0634--0.3274 mag at $\beta=6.5^\circ$ and do not
reproduce the three observed modulation curves simultaneously.  Because the
forward calculation uses blackbody intensities for both stars and the disk,
and its rigid-grid disk is isothermal, this comparison is
a differential geometrical diagnostic rather than an absolute spectral fit.

\subsection{Precessing disk states M2 and thickness sequence M3}\label{sec:m23}

M2 imports the radius, half-heights, temperature parameters, and rim-region
parameters from the 20 coplanar Djura\v{s}evi\'c light-curve solutions,
not from M0 or M1. The synthetic disk has $T(r)=T_d(R_d/r)^{a_T}$ and
a linear radial half-height law. Allowing the full set of 20 disk states from Table~\ref{tab:LCresults} to
precess at $\beta=3.5^\circ$ increases the response but not in the required
direction: $A_{\rm min,1}=8.59\times10^{-4}$ and
$A_{\rm min,2}=5.51\times10^{-4}$ cycles, so
$A_{\rm min,2}/A_{\rm min,1}=0.642$.  In M3 only the half-heights vary: $d_e=0.65$--$1.85\,R_\odot$ and
$d_c=2.49$--$3.92\,R_\odot$ follow the 20 tabulated states, with all other
disk parameters fixed at their mean values. M2 and M3 both use
$\Omega_0=0^\circ$; the prescribed parameters of each bin are fixed
while its disk orientation is set by precession. M3 gives a ratio of 0.702.  The corresponding
coplanar cyclic controls have large formal ratios because $A_{\rm min,1}$ is nearly
zero, but their absolute amplitudes are only 0.3--2.1\% of the observed
values.  Thus, disk-thickness variations cannot explain the disproportionately large secondary-eclipse shift.
This conclusion applies to the fitted outward-tapering disks.  A flared outer
disk could occult a larger fraction of the donor near orbital phase 0.5 and
could therefore increase the secondary response; such a geometry was not
favored by the phase-resolved light-curve solutions and was not tested here.
The M3 failure consequently does not exclude every possible vertically
structured disk.

\subsection{Precessing disk and donor asymmetry M4}\label{sec:m4}

M4 uses the mean diagnostic disk with $\beta=1^\circ$. Unlike the fitted
$\lambda_{\rm hs}$ in the Roche solutions, the hot region is placed
at the first ballistic intersection of the L1 stream with the rim.
This geometrical prescription assumes a circular orbit and neglects
pressure, magnetic forces, and stream overflow. The bright region is
offset by $181.74^\circ$ in the adopted longitude convention.

{M4 also includes a circular cool donor region, with parameters
listed in Table~\ref{tab:hybrid_parameters}.}
Its longitude relative to L1 is
\begin{equation}
 \lambda_{\rm s}(\Phi_{\rm L})=
 A_\lambda\sin\left[2\pi(\Phi_{\rm L}+\Phi_{\rm s})\right],
\end{equation}
The donor region remains on the L1-facing hemisphere. Its parameters
were selected using timing constraints and then held fixed; the region
is not a unique surface map or evidence for a magnetic spot.

\begin{table}[!ht]
\caption{Fixed parameters of the timing-only hybrid model M4, which combines
a precessing disk, impact-region emission, and a migrating donor asymmetry.}
\label{tab:hybrid_parameters}
\centering
\begin{tabular}{lr}
\hline\hline
Quantity & Adopted value \\
\hline
Disk tilt, $\beta$ & $1.0^\circ$ \\
{ Initial normal azimuth, $\Omega_0$} & $0^\circ$ \\
{Hot-region longitude (binary frame)} & 317.86--317.87$^\circ$ \\
{Bright--hot separation} & $181.74^\circ$ \\
\hline
Donor-spot radius, $\rho$ & $30^\circ$ \\
Donor-spot latitude & $0^\circ$ \\
Temperature factor, $k_T$ & 0.78 \\
Migration semi-amplitude, $A_\lambda$ & $33^\circ$ \\
Migration phase offset, $\Phi_{\rm s}$ & 0.4785 \\
\hline
Long-phase sampling & 20 bins \\
\hline
\end{tabular}
\tablefoot{The hot region follows the calculated impact. Its binary-frame longitude is nearly constant, but its disk-frame azimuth varies. The donor spot remains on the L1-facing hemisphere throughout the
cycle.  These parameters define a diagnostic timing surrogate and are not a
unique reconstruction of the donor's surface-brightness distribution or spot
geometry.}
\end{table}

\begin{figure}
\centering
\includegraphics[width=\columnwidth]{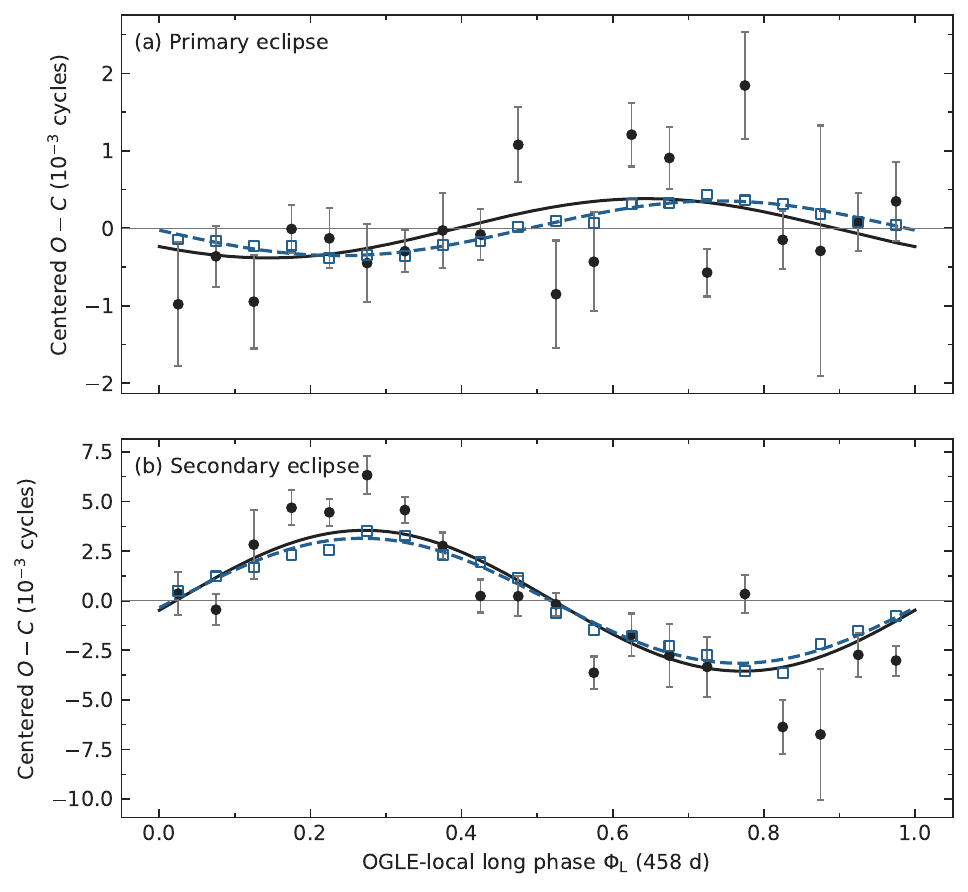}
\caption{
Observed and synthetic eclipse-center shifts on the OGLE-local
458-d clock. Filled black circles are the observed quadratic-minimum shifts,
with error bars, and the solid black curves are their weighted first-harmonic
fits. Open blue squares are the 20 synthetic shifts from the impact-anchored
$\beta=1^\circ$ donor--disk model, and the dashed blue curves are ordinary
least-squares first-harmonic fits to those points. Each observed or synthetic
series was centered by subtracting its fitted constant. No additional phase shift was applied to M4; the donor prescription already includes $\Phi_{\rm s}$.}
\label{fig:hybrid_timing}
\end{figure}

The impact-anchored donor--disk model is the first calculation in the hierarchy
that reproduces the observed ordering and approximate scale of both timings
(Table~\ref{tab:model_hierarchy}).  At four long phases near timing extrema, using exact polygon clipping for surface visibility, it gives $A_{\rm min,1}=0.859A_{\rm min,1,obs}$,
$A_{\rm min,2}=0.963A_{\rm min,2,obs}$, and
$A_{\rm min,2}/A_{\rm min,1}=10.41$.  In the 20-phase calculation,
a first-harmonic least-squares fit (adaptive visibility, with exact clipping for three secondary minima) gives $0.924A_{\rm min,1,obs}$,
$0.887A_{\rm min,2,obs}$, and
$A_{\rm min,2}/A_{\rm min,1}=8.91$; a harmonic fit that downweights large residuals gives 0.938, 0.870,
and 8.61, respectively.  Removing the bins at $\Phi_{\rm L}=0.775$ and 0.825
does not change this conclusion.  The secondary harmonic requires a rotation
of only $-0.0037$ long cycles, while the primary retains a phase discrepancy
of $+0.0948$ cycles.  The observed and synthetic timing curves are compared
in Fig.~\ref{fig:hybrid_timing}.

\begin{table*}
\caption{Observed and synthetic first-harmonic timing semi-amplitudes.}
\label{tab:model_hierarchy}
\centering
\begin{tabular}{lrrrrl}
\hline\hline
Test & $\beta$ & $A_{\rm min,1}$ & $A_{\rm min,2}$ & $A_{\rm min,2}/A_{\rm min,1}$ & Status \\
 & (deg) & \multicolumn{2}{c}{$(10^{-3}$ orbital cycles)} & & \\
\hline
Observed quadratic minima & -- & 0.383 & 3.552 & 9.282 & reference \\
M1: rigid mean disk & 1.0 & 0.316 & 0.126 & 0.40 & failure \\
M2: full Table~\ref{tab:LCresults} disk cycle & 3.5 & 0.859 & 0.551 & 0.642 & failure \\
M3: thickness-only disk cycle & 3.5 & 1.094 & 0.768 & 0.702 & failure \\
M4: impact-anchored donor--disk & 1.0 & 0.354 & 3.152 & 8.911 & near match \\
M5: frozen Roche donor prescription & 1.0 & 0.248 & 1.136 & 4.585 & failure \\
\hline
\end{tabular}
\tablefoot{M0, the static coplanar control, gives zero cyclic displacement and
is omitted from the numerical rows.  For M4, $A_{\rm min,1}$ and
$A_{\rm min,2}$
are obtained from ordinary least-squares first-harmonic fits to the 20
synthetic eclipse-center shifts shown in Fig.~\ref{fig:hybrid_timing}.
For M5, the entries likewise describe the parabolic minima of the predicted
profiles. In M5, {frozen} refers to the calibrated patterns and
coefficients; their prescribed brightness variations continue over the long cycle.
They are the same eclipse-center observable used in the other
rows.

}
\end{table*}

\begin{figure*}[!ht]
\sidecaption
\includegraphics[width=12cm]{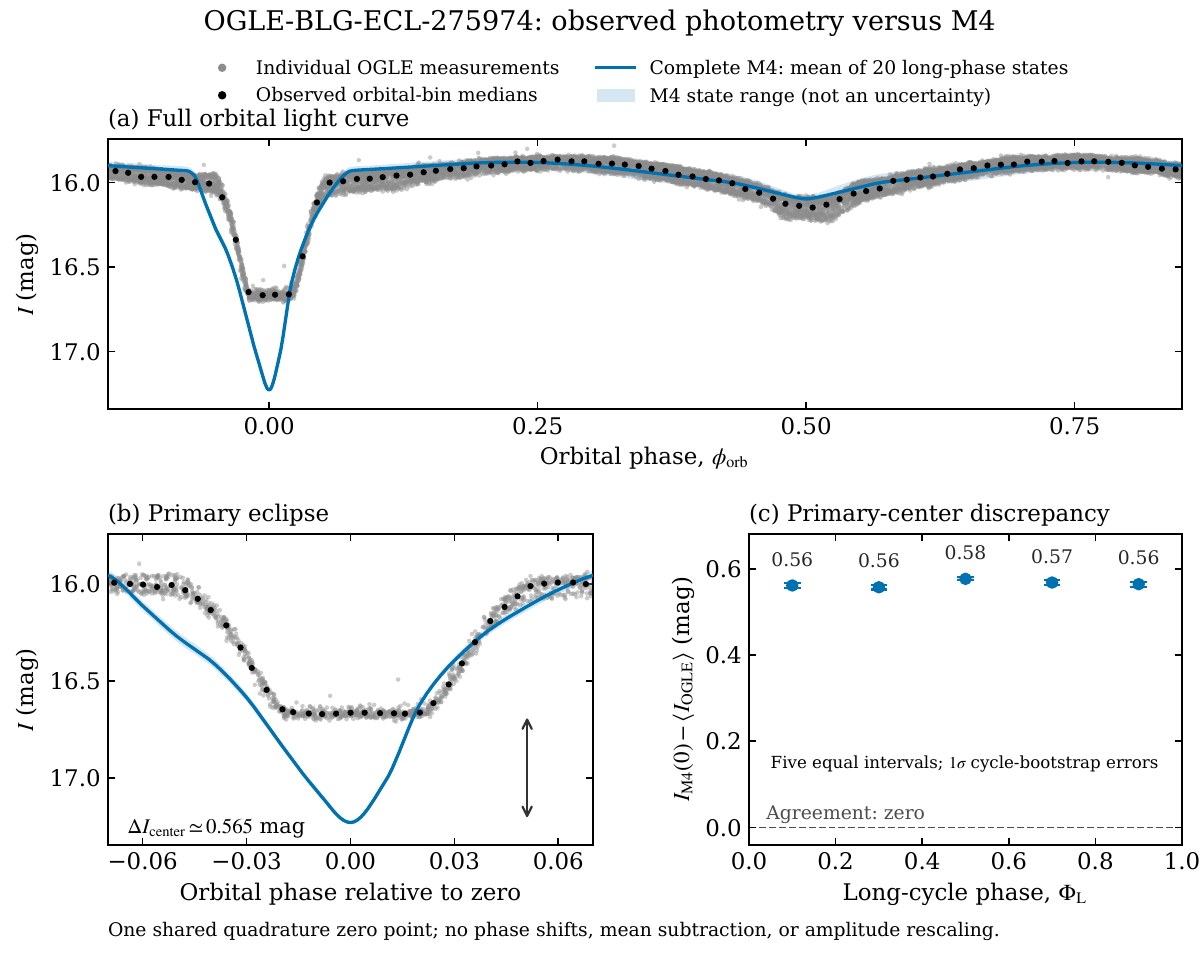}
\caption{Orbital-photometry test of M4, retaining the physical parameters and prescribed phase dependence used in the timing calculation. (a) Individual OGLE \(I\) measurements (gray), orbital-bin medians (black), and the mean of 20 model long phases (blue). Shading shows the model range, not an uncertainty. (b) Primary eclipse: the observed flat bottom contrasts with the pointed synthetic minimum. (c) Model minus observed central magnitude in five equal long-phase intervals. The 100 measurements within \(|\phi_{\rm orb}|\leq0.005\) are compared with M4 at orbital phase zero and the same long phases, without recentering. Only one additive magnitude constant, determined from both quadratures, is applied; no physical parameters, phases, or amplitudes are refitted. Error bars show the dispersion of 3000 whole-long-cycle resamples, with the magnitude constant re-estimated in each resample; they exclude model and passband systematics.}
\label{fig:m4_photometry}
\end{figure*}

M4 also fails the full orbital light curve, most clearly at the primary
eclipse. With one additive magnitude constant determined jointly from
measurements within 0.01 orbital cycles of both quadratures, its predicted
central magnitude is 0.565 mag fainter than observed. Figure~\ref{fig:m4_photometry} compares M4 at
orbital phase zero and the observed long phases with 100 measurements within
$|\phi_{\rm orb}|\leq0.005$; neither eclipse is recentered. The discrepancy
is 0.557--0.576 mag in five equal long-phase intervals and changes by less
than 0.002 mag for central half-windows of 0.0025--0.01 orbital cycles.
These brightness differences are not timing measurements. M4's deep,
pointed minimum lacks the observed flat bottom despite total gainer
occultation near zero: disk/rim visibility continues changing. Unlike the
fitted Roche model, M4 has a uniform 6718-K disk rather than a radial
temperature gradient and 3236-K mean outer rim, and constant half-height
rather than a half-height that decreases outward. Disk and rim supply about 61\% of its
phase-0.25 flux. We compare the disk structures qualitatively, not their
component flux fractions. This altered light distribution affects eclipse depth and
shape; its failure does not exclude precession of a photometrically
consistent disk.

The circular donor spot also fails: its phase-0.25 long-cycle semi-amplitude
is 0.02549 mag versus the 0.004303-mag residual allowed after disk subtraction.
The normalized scalar product of the required and predicted sine--cosine
coefficient pairs is $\cos(2\pi\Delta\Phi)=-0.706$, a shortest separation
of 0.375 long cycles. Preserving the timing amplitude requires a timing-to-
photometric-modulation ratio 5.92 times that of this spot.

\subsection{Donor surface-brightness test M5}\label{sec:m5}

M5 tests extended donor asymmetries using four normalized, dimensionless
surface-brightness patterns on the precessing disk-plus-impact baseline
with $\beta=1^\circ$.
{ Even patterns describe broad $L_1$-face redistribution
($P_2$) and symmetric equatorial sectors about $45^\circ$ from the $L_1$
meridian, near the terminators ($T_{45}$). Odd patterns $Q_1$ and $Q_3$
are first- and third-order antisymmetric longitudinal, Legendre-like
functions spanning eclipse-chord asymmetries; $Q_3$ is orthogonalized
against $Q_1$. Far-side compensation preserves mean donor luminosity
and quadrature flux. These patterns identify neither physical structures
nor magnetic multipoles.}
{Here, {frozen} means that calibrated patterns and coefficients
remain fixed, while the prescribed donor brightness varies over the long cycle.}
Each pattern is multiplied by
$a\sin(2\pi\Phi_{\rm L})+b\cos(2\pi\Phi_{\rm L})$; the $(a,b)$ pairs
for $P_2$, $T_{45}$, $Q_1$, and $Q_3$ are
$(-0.145,-0.527)$, $(0.079,0.414)$, $(0.0185,0.0044)$, and
$(-0.490,0.138)$ in the adopted basis normalization.
The coefficients were fitted jointly to the observed first-harmonic variations of profile displacement, 
asymmetry, and depth in both eclipses, not directly to their quadratic centers. 
This calibration used synthetic profiles at four long-cycle phases and is not an independent prediction.
However, with the fitted coefficients held fixed while evaluating the prescribed
surface variations at all 20 long phases, M5 recovers only 0.320 of the weighted physical
$A_{\rm min,2}$ and 0.466 of the observed
{ first-harmonic semi-amplitude of $q_{O,2}$ (secondary eclipse).}

\begin{figure*}[!ht]
\sidecaption
\includegraphics[width=12cm]{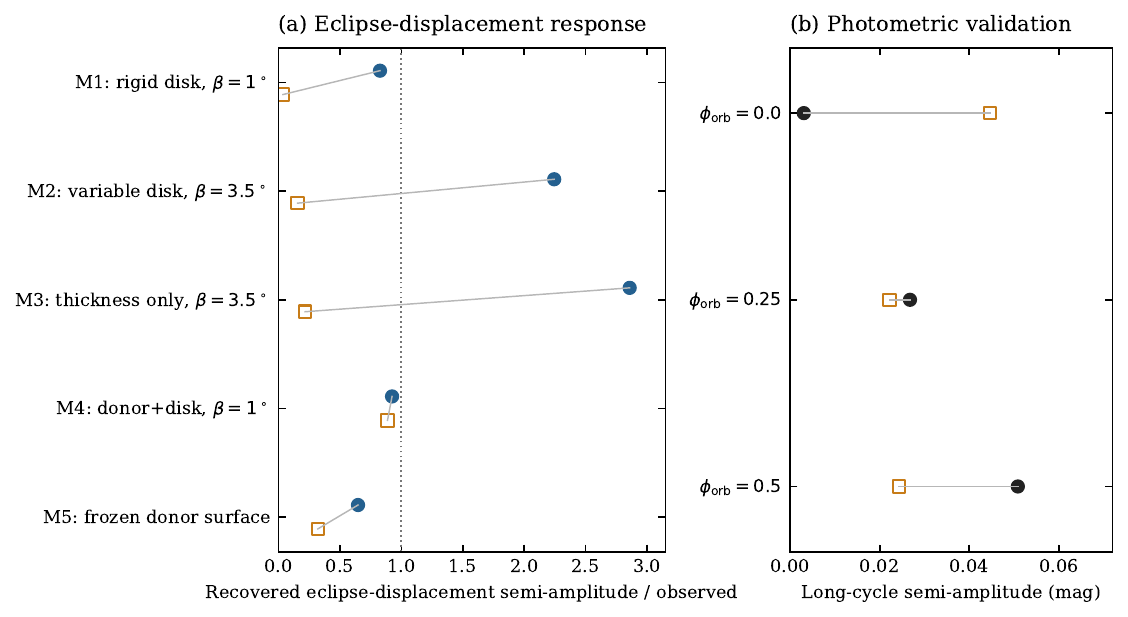}
\caption{Summary of the model hierarchy.  Panel (a) compares the recovered
primary (filled blue circles) and secondary (open orange squares)
eclipse-displacement semi-amplitudes, each divided by its observed value; the
dotted line marks equality.  Panel (b) compares observed OGLE values (filled
black circles) and M5 predictions (open orange squares) for the long-cycle
photometric semi-amplitude.  Gray segments join the two quantities being
compared and do not represent fits.  M4 is the only calculation that places
both eclipse displacements near unity, whereas M5 fails at the eclipse centers
despite its reasonable photometric response at orbital phase 0.25.}
\label{fig:validation_summary}
\end{figure*}

The same M5 prescription, not a separate model, fails differential photometry at both eclipse centers:
after subtracting the mean offset, rms residuals are 30.2 and 19.5 mmag
at phases 0 and 0.5, respectively. At phase 0.25 they are 5.1 mmag, with
0.829 of the observed long-cycle semi-amplitude
(Fig.~\ref{fig:validation_summary}). Matching out-of-eclipse variation thus
does not ensure an adequate eclipse radiation field.

\subsection{Applegate mass transfer: an intrinsic-timing control}\label{sec:applegate}
The large ratio $A_{\rm min,2}/A_{\rm min,1}$ argues against a purely common shift in the physical conjunction times,
but does not prove that the intrinsic contribution is zero.  We therefore
evaluated a minimal Applegate--mass-transfer chain using the 458-d magnetic
cycle \citep{1992ApJ...385..621A}.  At the maximum energetically allowed modulation, the donor-radius
change is $\Delta R/R=6.84\times10^{-6}$ and the mass-transfer-rate
semi-amplitude is only $2.20\times10^{-3}$ of its mean.  The resulting true
orbital $O-C$ semi-amplitude is $2.17\times10^{-5}$ cycles, or 0.470 min and
$0.0061\,A_{\rm min,2,obs}$ (or $0.057\,A_{\rm min,1,obs}$).  The mass-transfer-rate modulation without directional stream effects also produces a transverse torque tending to align the disk and a nodal component that cancels over the four
tested orientations.  This excludes the minimal Applegate--mass-transfer sequence considered here as the dominant intrinsic timing source, but not a magnetized or vertically deflected stream,
overflow, a delayed disk response, or magnetohydrodynamic forcing.

\newcommand{\lightcurveparameterstable}{
\begin{table*}
\caption{Light-curve fit parameters for the $I$-band data segments, with errors, mean, and standard deviation.}
\label{tab:LCresults}
\centering
\begin{tabular}{l rrrrrrrrrrrr}
\hline
\hline
$\Phi_{\rm l}$& $T_{\rm disk}$& $a_T$& $R_{\rm disk}$ &$d_e$ &$d_c$& $A_{\rm hs}$& $\theta_{\rm hs}$& $\lambda_{\rm hs}$ & $\theta_{\rm rad}$&$A_{\rm bs}$ & $\theta_{\rm bs}$&$\lambda_{\rm bs}$ \\
 & $\pm$129 & $\pm$0.04& $\pm$0.61 & $\pm$0.25 & $\pm$0.30  & $\pm$0.08 &$\pm$0.58& $\pm$0.74 &$\pm$6.51&$\pm$0.06 & $\pm$5.35 & $\pm$12.26 \\
  & (K) & & ($R_\odot$) & ($R_\odot$) & ($R_\odot$) &  & ($^\circ$) & ($^\circ$)  & ($^\circ$) & & ($^\circ$)  & ($^\circ$)  \\
\hline
0.025& 3262& 0.69& 7.09& 1.62& 2.49& 1.54& 22.45& 349.66& 5.51& 1.24& 42.92& 177.13\\
0.075& 3333& 0.72& 7.76& 1.64& 2.62& 1.52& 22.88& 348.27& 10.58& 1.27& 42.65& 182.86\\
0.125& 3191& 0.58& 6.74& 1.67& 2.57& 1.59& 23.63& 348.40& 10.77& 1.31& 50.77& 177.22\\
0.175& 3342& 0.73& 7.51& 1.52& 2.98& 1.47& 23.49& 349.21& 10.92& 1.23& 37.27& 157.81\\
0.225& 3291& 0.71& 7.16& 1.75& 2.69& 1.45& 23.52& 348.70& 9.82& 1.18& 47.98& 169.22\\
0.275& 3418& 0.74& 7.75& 1.63& 3.17& 1.44& 23.07& 348.73& 8.06& 1.19& 52.82& 160.87\\
0.325& 3221& 0.73& 8.52& 1.44& 3.24& 1.39& 23.54& 349.10& 3.03& 1.12& 54.91& 173.89\\
0.375& 2836& 0.75& 8.23& 1.22& 3.36& 1.57& 24.00& 350.00& -4.52& 1.29& 44.38& 170.18\\
0.425& 3058& 0.74& 9.69& 1.40& 3.28& 1.42& 23.46& 349.01& -9.80& 1.22& 50.44& 170.63\\
0.475& 2956& 0.69& 9.25& 1.53& 2.92& 1.39& 23.91& 349.05& -12.76& 1.12& 56.15& 204.51\\
0.525& 2880& 0.67& 9.61& 1.42& 3.03& 1.59& 23.46& 349.42& -9.68& 1.28& 53.48& 172.62\\
0.575& 3199& 0.74& 9.00& 1.00& 3.71& 1.44& 23.72& 348.00& -6.93& 1.16& 51.64& 163.95\\
0.625& 3264& 0.75& 9.32& 0.65& 3.92& 1.60& 23.33& 347.34& 10.10& 1.22& 55.62& 172.80\\
0.675& 3359& 0.66& 7.64& 1.85& 2.78& 1.37& 23.45& 348.36& -13.91& 1.17& 54.58& 133.64\\
0.725& 3116& 0.72& 7.51& 1.51& 2.93& 1.53& 23.77& 349.78& -17.96& 1.12& 42.15& 150.91\\
0.775& 3475& 0.66& 9.69& 1.39& 3.14& 1.35& 23.63& 348.55& -8.83& 1.26& 55.12& 166.24\\
0.825& 3427& 0.75& 8.93& 1.52& 3.04& 1.53& 21.05& 348.35& -4.64& 1.21& 53.99& 186.34\\
0.875& 3324& 0.74& 8.76& 1.43& 2.91& 1.54& 23.05& 347.30& 5.88& 1.29& 44.22& 165.27\\
0.925& 3496& 0.72& 7.94& 1.59& 3.01& 1.54& 22.96& 348.91& 1.92& 1.27& 54.39& 175.66\\
0.975& 3272& 0.70& 8.00& 1.53& 2.59& 1.56& 23.15& 348.17& 7.22& 1.27& 45.29& 177.32\\
\hline      
{\rm average} & 3236 & 0.71 & 8.31 & 1.47 & 3.02 & 1.49 & 23.28 & 348.71 & -0.26 & 1.22 & 49.54 & 170.45 \\
{\rm std}     & 186  & 0.04 & 0.93 & 0.27 & 0.37 & 0.08 & 0.65 & 0.73 & 9.67 & 0.06 & 5.69 & 14.20 \\
\hline
\end{tabular}

\end{table*}

}

\section{Evolutionary status}\label{sec:evolution}

{We modeled the evolution of both stars} with \texttt{MESA} revision 10398 \citep{2011ApJS..192....3P,2015ApJS..220...15P} at $Z=0.02$. Stellar winds follow \citet{2001A&A...369..574V} for
surface hydrogen abundances above 0.4 and \citet{2000A&A...360..227N} below.
Matter removed by the stellar winds carries the specific orbital angular
momentum of the mass-losing star. Roche-lobe overflow is calculated according
to \citet{1988A&A...202...93R}, and the composition of the accreted material is taken to be
that of the donor surface.

The best agreement with the present system was obtained for a non-conservative
evolutionary sequence, assuming an accretion efficiency of 0.5. The initial
binary consisted of a primary of $2.3\,M_{\odot}$ and a secondary of
$2.1\,M_{\odot}$, with an initial orbital period of
$P_{\rm orb}=3$ days. During the subsequent mass-transfer evolution, the
system evolves toward longer orbital periods and reaches a configuration with
$P_{\rm orb}=15.05$ days, closely matching the present DPV state. At this
stage, the model predicts a gainer mass of
$M_{\rm g}=2.86\,M_{\odot}$ and a donor mass of
$M_{\rm d}=0.78\,M_{\odot}$. The corresponding stellar parameters are
$T_{\rm g}=10820$ K and $R_{\rm g}=2.6\,R_{\odot}$ for the gainer, and
$T_{\rm d}=4390$ K and $R_{\rm d}=10.76\,R_{\odot}$ for the donor.
These values reproduce satisfactorily the first set of observational
parameters adopted for the system, supporting an evolutionary scenario in
which the donor has been substantially stripped while the gainer has increased
its mass only partially. A total of 0.76 $M_{\odot}$ has been lost in the process. 
Conservative evolutionary sequences were less
successful: for the explored initial masses, the systems either evolved into
contact or remained at significantly shorter orbital periods, with a maximum
period of approximately 8 days. This suggests that non-conservative mass
transfer is required to reproduce the observed long-period DPV configuration,
and that the system is likely evolving toward a more strongly stripped donor
accompanied by further mass and angular-momentum loss from the binary.

\section{Discussion}

\subsection{What the eclipse timings do and do not establish}

The original Djura\v{s}evi\'c fits (Sect.~\ref{sec:original_roche_timings})
demonstrate that a good orbital-profile fit need not reproduce both
eclipse-center curves.

M4 reproduces the timing ordering, approximate scale, and secondary phase over
20 long-phase bins, with disk orientation and impact emission contributing
mainly to the primary response and a donor asymmetry to the secondary.
The photometric failures of M4 and M5
(Sects.~\ref{sec:m4} and \ref{sec:m5}) preclude a joint interpretation.
The timing therefore contains two conceptually distinct terms,
\begin{equation}
 (O-C)_j(t)=\Delta_{\rm dyn}(t)+\Delta_{{\rm morph},j}(t),
 \qquad j=1,2,
\end{equation}
where $\Delta_{\rm dyn}$ is a conjunction-time displacement and
$\Delta_{{\rm morph},j}$ is the eclipse-specific brightness and occultation
response. The robust 14.4-mmag secondary odd mode establishes a substantial
morphological contribution; the bounded Applegate calculation excludes only
the particular intrinsic chain tested here as its dominant source.

The tested disk-only models are insufficient, although prescribed precession
contributes to the best timing-only construction. It is not established as
necessary: a coplanar
disk with variable azimuthal brightness can also displace a minimum, and no
comparison allowing the same asymmetric radiation field in both geometries
has excluded $\beta=0$. At orbital phase 0.25, the M4 disk-plus-rim maximum brightness at
$\Phi_{\rm L}=0.0016$ agrees closely with the observed 0.9841 modulo one cycle.
This phase agreement is consistent with a geometrical contribution but is not unique to precession: disk
radius, thickness, temperature, and impact luminosity can follow the same
mass-transfer cycle.

The ring approximation of \citet{2026ApJ..1000..130J} predicts precession
periods of 900--906 d for the adopted masses, separation, and
$R_{\rm disk}=8.31\,R_\odot$. Matching 450.34 d would require an effective
radius near $13.2\,R_\odot$. Alternatively, two maxima per nodal cycle could
associate the photometric period with half an approximately 900-d precession
period. The predominantly single-wave observations do not show the required
near-symmetry between orientations, but do not exclude this possibility.
This is a timescale tension, not a rejection of precession. The prescribed
orientation sequences also do not supply a mechanism to excite and maintain
a tilt against dissipation.

A discriminating test would compare tilted and coplanar configurations
with the same brightness freedom on withheld long-phase data. Phase-resolved
spectroscopy and polarimetry could constrain orientation and stream geometry.

\subsection{The system in the context of Double Periodic Variables}

The period ratio 29.9 and $q=0.26\pm0.04$ are typical of DPVs
\citep{Mennickent2016}.
{The stripped donor favors our non-conservative sequence
(Sect.~\ref{sec:evolution}); masses require spectroscopic confirmation.
A possible endpoint is a Be+low-mass helium-star binary
\citep{2021AJ....161..248W}, rather than a Be/X-ray progenitor
\citep{2020MNRAS.495L.139T}, if the gainer retains rapid rotation.}

\subsection{Disk changes during the long cycle}

The fitted radius and central half-height vary by 11--12\%, with
the smallest disk near maximum light. The relative mass-transfer proxy ranges
from 1.00 to 2.51 (typical uncertainty approximately 15\%) and peaks
near maximum light. Variable gainer obscuration can {offset
increased disk area.} Impact luminosity could change before
the disk responds, but fitted spots can also absorb
{unmodeled brightness changes.} Similar phase-0.5 variability {occurs}
in other DPVs \citep{2026A&A...709A.126M,2025A&A...701A..90G,2025A&A...693A.217M}.

\section{Conclusions}

The 32.5-yr photometry and model tests of the fully eclipsing DPV \var\
lead to the following conclusions.
\begin{enumerate}
\setlength{\itemsep}{0pt}
\setlength{\parskip}{0pt}
\setlength{\parsep}{0pt}
\setlength{\topsep}{2pt}
\item The global periods are $P_{\rm orb}=15\fd05307(5)$ and
$P_{\rm long}=450\fd3(5)$; the 20 phase-resolved profiles use the local
458-d clock. Photometric solutions imply a $2.91\,M_\odot$ gainer,
a $0.76\,M_\odot$ Roche-filling donor, and a mean disk radius
$8.31\,R_\odot$, consistent with stripped-donor, non-conservative evolution.
Disk radius and central thickness vary by approximately 11--12\%, and
the relative mass-transfer proxy by a factor of 2.5; these are not dynamical
mass or absolute transfer measurements.
\item The eclipse-center displacements have first-harmonic semi-amplitudes
$A_{\rm min,1}=(3.83\pm0.27)\times10^{-4}$ and
$A_{\rm min,2}=(3.55\pm0.11)\times10^{-3}$ orbital cycles.
Their ratio of about 9.3 excludes a purely common conjunction shift as the complete
explanation. A secondary derivative-equivalent shift of 0.00315 cycles
and a nearly co-phased 14.4-mmag ingress--egress asymmetry establish a
substantial morphological contribution.
The original coplanar Djura\v{s}evi\'c fits reproduce much of the
sampling-dependent primary timing variation, but not the secondary modulation.
\item The tested disk-only precession models predict the opposite timing
hierarchy. The hybrid disk, impact-region, and migrating-donor construction
M4 matches the ordering, approximate amplitudes, and secondary phase, but
fails independent photometry, including a primary minimum about 0.57 mag too
faint with an incorrect shape. M5's more flexible donor surface also fails
the physical secondary minimum; these particular donor constructions are
inadequate as complete explanations.
\item The bounded Applegate--mass-transfer chain cannot dominate the observed
secondary displacement. More complex stream--disk coupling remains untested.
\item Precession can displace photometric minima {but is not established
as necessary. No tested configuration explains timings and photometry together.
Future coplanar variable-asymmetry tests must jointly predict profiles,
minima, depths, and quadrature photometry.}
\end{enumerate}

\begin{acknowledgements}
We thank the anonymous referee for the careful reading and constructive
suggestions that improved the clarity and scope of this work.
RM acknowledges support by the ANID BASAL project Centro de Astrof{\'{i}}sica y Tecnolog{\'{i}}as Afines ACE210002 (CATA). This work has been co-funded by the National Science Centre, Poland, grant No. 2022/45/B/ST9/00243. G.\,Djura\v{s}evi\'c and J.\,Petrovi\'c acknowledge the funding provided by the Science Fund of the Republic of Serbia through project \#7337 ”Modeling Binary Systems That End in Stellar Mergers and Give Rise to Gravitational Waves” (MOBY). This research utilized OpenAI's GPT-5.6 via ChatGPT for code generation and text editing under human supervision; the authors assume full responsibility for all final outputs.
\end{acknowledgements}

{}

 \begin{appendix}

\section{Error estimates}\label{app:errors}

The light-curve solution constrains dimensionless quantities such as the mass
ratio and fractional radii, but it does not determine the absolute mass scale
without radial velocities or an external stellar calibration.  We therefore
write all propagated uncertainties in terms of the adopted gainer-mass scale,
$M_1$, the photometric mass ratio
\begin{equation}
q \equiv \frac{M_2}{M_1},
\end{equation}
and the orbital period, $P$.  The numerical estimates below adopt
$M_1=2.91\,M_\odot$, $q=0.26\pm0.04$, and
$P=15.05307\,\mathrm{d}$. These are adopted input uncertainties;
the photometric $q$ allowance is not a covariance-derived standard error.
The following propagation assumes independent $M_1$ and $q$ and cannot
replace a joint distribution of the stellar calibration and
Roche light-curve solution.

For the hot component, a local main-sequence-like calibration may be written
as $L_1\propto M_1^{\alpha_1}$ and $R_1\propto M_1^{\beta_1}$.  Combining
these relations with $L_1=4\pi\sigma R_1^2T_1^4$ gives
\begin{equation}
T_1^4\propto M_1^{\alpha_1-2\beta_1},\qquad
\frac{\sigma_{M_1}}{M_1}
=\frac{4}{|\alpha_1-2\beta_1|}\frac{\sigma_{T_1}}{T_1}.
\end{equation}
Adopting $\alpha_1=3.5$, $\beta_1=0.7$, and
$\sigma_{T_1}/T_1=0.06$ yields a fractional uncertainty of approximately
$0.11$.  We round this to $0.12$ because the gainer may not obey a single-star
main-sequence calibration after mass transfer.  Thus, the adopted scale should
be regarded as $M_1=2.91\pm0.35\,M_\odot$, not as a dynamical measurement.

For the cool Roche-lobe-filling giant, a total-mass relation
$L_2\propto M_2^\alpha$ is not appropriate.  Shell-burning giants instead
approximately follow a core-mass--luminosity relation
\citep{1970A&A.....6..426R,2000A&A...360..617M}, which we write locally as
\begin{equation}
L_2\propto M_{\mathrm{c},2}^{\eta_{\rm g}}.
\end{equation}
We adopt $\eta_{\rm g}=6$ as a representative value and use
$5\leq\eta_{\rm g}\leq7$ as a sensitivity interval.  This relation constrains
the core mass, not the total donor mass.  The latter follows from the measured
mass ratio,
\begin{equation}
M_2=qM_1,
\end{equation}
and, neglecting covariance between $M_1$ and $q$,
\begin{equation}
\left(\frac{\sigma_{M_2}}{M_2}\right)^2
=\left(\frac{\sigma_{M_1}}{M_1}\right)^2
+\left(\frac{\sigma_q}{q}\right)^2.
\end{equation}
The adopted values give $M_2=0.76\pm0.15\,M_\odot$.

Kepler's third law can be written directly in terms of the independent inputs,
\begin{equation}
a=\left[\frac{G M_1(1+q)P^2}{4\pi^2}\right]^{1/3}.
\end{equation}
For independent errors,
\begin{equation}
\left(\frac{\sigma_a}{a}\right)^2
=\frac{1}{9}\left[
\left(\frac{\sigma_{M_1}}{M_1}\right)^2
+\left(\frac{q}{1+q}\frac{\sigma_q}{q}\right)^2
+4\left(\frac{\sigma_P}{P}\right)^2
\right].
\end{equation}
The period error is negligible here, giving
$a=39.56\pm1.64\,R_\odot$.

For the donor, Eggleton's volume-equivalent Roche-lobe radius
\citep{1983ApJ...268..368E} is
\begin{equation}
R_{\mathrm{L},2}=a f(q),\qquad
f(q)=\frac{0.49q^{2/3}}
{0.6q^{2/3}+\ln(1+q^{1/3})},
\end{equation}
where the same convention $q=M_2/M_1$ must be used.  Defining the
dimensionless logarithmic derivative
\begin{equation}
\zeta(q)\equiv\frac{\partial\ln f}{\partial\ln q}
=\frac{2}{3}-
\frac{0.4q^{2/3}+q^{1/3}/[3(1+q^{1/3})]}
{0.6q^{2/3}+\ln(1+q^{1/3})},
\end{equation}
we obtain $\zeta(0.26)=0.2699$.  Because $a$ itself depends on $q$, it is
preferable to propagate directly from $M_1$, $q$, and $P$:
\begin{equation}
\left(\frac{\sigma_{R_{\mathrm{L},2}}}{R_{\mathrm{L},2}}\right)^2
=\frac{1}{9}\left(\frac{\sigma_{M_1}}{M_1}\right)^2
+\left[\frac{q}{3(1+q)}+\zeta(q)\right]^2
 \left(\frac{\sigma_q}{q}\right)^2
+\frac{4}{9}\left(\frac{\sigma_P}{P}\right)^2.
\end{equation}
This gives $R_{\mathrm{L},2}=10.70\pm0.70\,R_\odot$.  If $a$ and $q$ are
instead treated as independent measured quantities, the equivalent
dimensionless expression is
\begin{equation}
\left(\frac{\sigma_{R_{\mathrm{L},2}}}{R_{\mathrm{L},2}}\right)^2
=\left(\frac{\sigma_a}{a}\right)^2
+\zeta(q)^2\left(\frac{\sigma_q}{q}\right)^2,
\end{equation}
with an additional covariance term
$2\zeta\,\mathrm{Cov}(\ln a,\ln q)$ when the two quantities are correlated.

The propagated luminosity uncertainty is
\begin{equation}
\left(\frac{\sigma_{L_2}}{L_2}\right)^2
=4\left(\frac{\sigma_{R_2}}{R_2}\right)^2
+16\left(\frac{\sigma_{T_2}}{T_2}\right)^2
+16\,\mathrm{Cov}(\ln R_2,\ln T_2).
\end{equation}
Neglecting the covariance, using $\sigma_{R_2}/R_2=0.066$ and
$\sigma_{T_2}/T_2=240/4100$, gives $\sigma_{L_2}/L_2\simeq0.27$.
Under the adopted giant relation, this corresponds to
\begin{equation}
\frac{\sigma_{M_{\mathrm{c},2}}}{M_{\mathrm{c},2}}
=\frac{1}{\eta_{\rm g}}\frac{\sigma_{L_2}}{L_2}
\simeq0.045
\end{equation}
for $\eta_{\rm g}=6$; the range $5\leq\eta_{\rm g}\leq7$ gives
$0.039$--$0.054$.  This formal core-mass uncertainty must not be quoted as an
uncertainty in the total donor mass.

Finally, in solar units,
\begin{equation}
\log g_i=\log g_\odot+\log\left(\frac{M_i}{M_\odot}\right)
-2\log\left(\frac{R_i}{R_\odot}\right).
\end{equation}
The general first-order propagation is
\begin{equation}
\sigma^2_{\log g_i}=\frac{1}{(\ln10)^2}\left[
\sigma^2_{\ln M_i}+4\sigma^2_{\ln R_i}
-4\,\mathrm{Cov}(\ln M_i,\ln R_i)\right].
\end{equation}
For the donor, propagating directly from $M_1$, $q$, and $P$ gives
\begin{equation}
\begin{aligned}
\sigma^2_{\log g_2}=\frac{1}{(\ln10)^2}\Bigg\{&
\frac{1}{9}\left(\frac{\sigma_{M_1}}{M_1}\right)^2
+\frac{16}{9}\left(\frac{\sigma_P}{P}\right)^2\\
&+\left[1-2\left(\frac{q}{3(1+q)}+\zeta\right)\right]^2
\left(\frac{\sigma_q}{q}\right)^2\Bigg\}.
\end{aligned}
\end{equation}
The resulting propagated uncertainty is 0.028 dex. Table~\ref{tab:system}
retains a conservative allowance of 0.05 dex, but no additional systematic
variance has been measured. Neither value includes a calibrated uncertainty
distribution for the photometric $q$-search or the stellar-mass calibration.
For the gainer, using $\sigma_{M_1}/M_1=0.12$ and the light-curve radius error
$\sigma_{R_1}/R_1=0.37/3.08$ gives $\sigma_{\log g_1}\simeq0.12$ dex
if their covariance is neglected. Because the absolute radius and mass
share a scale calibration, that covariance cannot in general be assumed
to vanish; the value is an approximate adopted allowance, not a full
joint error calculation.

\clearpage

\onecolumn
\section{Supplementary observational and modeling material}
\label{app:additional}

This appendix provides the observations and fit parameters cited in the text.

\begin{table}[!ht]
\centering
\caption{Times of primary minima used in the O--C analysis.}
\label{tab:oc_minima}
\scriptsize
\setlength{\tabcolsep}{4.5pt}
\begin{tabular}{@{}r l r l r l r l @{}}
\toprule
$T_{\rm min}$ & Band & $T_{\rm min}$ & Band & $T_{\rm min}$ & Band & $T_{\rm min}$ & Band \\
\cmidrule(lr){1-2} \cmidrule(lr){3-4} \cmidrule(lr){5-6} \cmidrule(lr){7-8}
-903.81109 & MACHO $R_M$ & -903.47006 & MACHO $B_M$ & -873.73664 & MACHO $R_M$ & -873.58215 & MACHO $B_M$ \\
-858.59340 & MACHO $R_M$ & -858.28806 & MACHO $B_M$ & -813.42038 & MACHO $R_M$ & -813.13936 & MACHO $B_M$ \\
-783.20450 & MACHO $R_M$ & -783.08113 & MACHO $B_M$ & -106.10786 & MACHO $R_M$ & -105.66468 & MACHO $B_M$ \\
-75.86674 & MACHO $R_M$ & -75.59218 & MACHO $B_M$ & -60.78618 & MACHO $R_M$ & -60.52065 & MACHO $B_M$ \\
-45.76535 & MACHO $R_M$ & -45.46536 & MACHO $B_M$ & 224.75757 & MACHO $R_M$ & 225.31297 & MACHO $B_M$ \\
511.20194 & EROS $R_E$ & 511.30809 & EROS $B_E$ & 526.22288 & EROS $R_E$ & 556.33845 & EROS $R_E$ \\
571.43627 & MACHO $R_M$ & 571.70179 & MACHO $B_M$ & 601.57010 & EROS $R_E$ & 601.88911 & EROS $B_E$ \\
617.02685 & MACHO $R_M$ & 617.15707 & MACHO $B_M$ & 631.73838 & EROS $R_E$ & 632.12457 & MACHO $R_M$ \\
632.35655 & MACHO $B_M$ & 661.74921 & MACHO $R_M$ & 662.25694 & MACHO $B_M$ & 706.87233 & EROS $R_E$ \\
706.98170 & EROS $B_E$ & 902.58910 & EROS $R_E$ & 902.63272 & EROS $B_E$ & 932.53646 & EROS $R_E$ \\
932.69769 & EROS $B_E$ & 962.84980 & MACHO $R_M$ & 963.34194 & MACHO $B_M$ & 992.82490 & MACHO $B_M$ \\
993.19133 & MACHO $R_M$ & 1007.44314 & EROS $B_E$ & 1023.13142 & EROS $B_E$ & 1038.17312 & EROS $B_E$ \\
1052.96748 & MACHO $R_M$ & 1053.05978 & MACHO $B_M$ & 1068.17224 & EROS $R_E$ & 1068.29197 & EROS $B_E$ \\
1249.10384 & MACHO $R_M$ & 1249.55717 & MACHO $B_M$ & 1263.87845 & EROS $B_E$ & 1263.93059 & EROS $R_E$ \\
1278.75496 & EROS $R_E$ & 1278.91693 & EROS $B_E$ & 1279.19645 & MACHO $R_M$ & 1279.48906 & MACHO $B_M$ \\
1293.82090 & EROS $B_E$ & 1293.92486 & EROS $R_E$ & 1294.06221 & MACHO $R_M$ & 1294.30502 & MACHO $B_M$ \\
1308.97170 & MACHO $R_M$ & 1308.97808 & EROS $R_E$ & 1309.05736 & EROS $B_E$ & 1309.37002 & MACHO $B_M$ \\
1323.98491 & MACHO $R_M$ & 1324.31931 & MACHO $B_M$ & 1338.99693 & MACHO $R_M$ & 1339.09003 & EROS $R_E$ \\
1339.20537 & EROS $B_E$ & 1339.42487 & MACHO $B_M$ & 1354.16855 & MACHO $B_M$ & 1354.17516 & MACHO $R_M$ \\
1354.29546 & EROS $B_E$ & 1368.58737 & MACHO $R_M$ & 1369.45724 & MACHO $B_M$ & 1384.30555 & MACHO $R_M$ \\
1384.60732 & MACHO $B_M$ & 1399.34981 & MACHO $R_M$ & 1399.42020 & EROS $B_E$ & 1399.48078 & EROS $R_E$ \\
1399.68356 & MACHO $B_M$ & 1414.40954 & MACHO $R_M$ & 1414.43356 & EROS $B_E$ & 1414.48627 & EROS $R_E$ \\
1414.70468 & MACHO $B_M$ & 1429.45762 & MACHO $R_M$ & 1429.74066 & MACHO $B_M$ & 1444.75882 & MACHO $B_M$ \\
1444.83341 & MACHO $R_M$ & 1625.04200 & EROS $B_E$ & 1625.11804 & EROS $R_E$ & 1640.04328 & EROS $B_E$ \\
1640.15137 & EROS $R_E$ & 1655.21773 & EROS $R_E$ & 1655.33671 & EROS $B_E$ & 1700.60436 & EROS $R_E$ \\
1700.60592 & EROS $B_E$ & 1715.37246 & EROS $R_E$ & 1715.69407 & EROS $B_E$ & 1730.71609 & EROS $B_E$ \\
1730.75909 & EROS $R_E$ & 1745.56544 & EROS $B_E$ & 1745.57177 & EROS $R_E$ & 1760.58994 & EROS $R_E$ \\
1760.67726 & EROS $B_E$ & 1775.45472 & EROS $R_E$ & 1775.59237 & EROS $B_E$ & 1790.64789 & EROS $B_E$ \\
1790.68628 & EROS $R_E$ & 2031.61865 & EROS $B_E$ & 2031.63791 & EROS $R_E$ & 2046.34520 & EROS $R_E$ \\
2046.47748 & EROS $B_E$ & 2061.56234 & EROS $B_E$ & 2061.61839 & EROS $R_E$ & 2076.75099 & EROS $B_E$ \\
2076.75114 & EROS $R_E$ & 2091.54928 & EROS $R_E$ & 2106.71958 & EROS $B_E$ & 5297.94298 & OGLE $I$ \\
5312.98932 & OGLE $I$ & 5328.04623 & OGLE $I$ & 5343.10380 & OGLE $I$ & 5358.15652 & OGLE $I$ \\
5388.28224 & OGLE $I$ & 5403.28142 & OGLE $I$ & 5433.43025 & OGLE $I$ & 5448.46805 & OGLE $I$ \\
5644.16918 & OGLE $I$ & 5659.21838 & OGLE $I$ & 5674.17114 & OGLE $I$ & 5689.33266 & OGLE $I$ \\
5704.59144 & OGLE $I$ & 5734.46951 & OGLE $I$ & 5749.50780 & OGLE $I$ & 5764.59494 & OGLE $I$ \\
5779.66875 & OGLE $I$ & 5794.69106 & OGLE $I$ & 5824.79637 & OGLE $I$ & 5839.84925 & OGLE $I$ \\
5990.38629 & OGLE $I$ & 6005.54394 & OGLE $I$ & 6020.60176 & OGLE $I$ & 6020.78998 & OGLE $V$ \\
6035.79207 & OGLE $I$ & 6050.63445 & OGLE $I$ & 6065.70034 & OGLE $I$ & 6080.70953 & OGLE $I$ \\
6095.75032 & OGLE $I$ & 6110.98199 & OGLE $I$ & 6125.86573 & OGLE $I$ & 6140.91531 & OGLE $I$ \\
6155.97008 & OGLE $I$ & 6171.01726 & OGLE $I$ & 6186.07897 & OGLE $I$ & 6201.19722 & OGLE $I$ \\
6216.22671 & OGLE $I$ & 6351.53314 & OGLE $I$ & 6381.76803 & OGLE $I$ & 6396.81366 & OGLE $I$ \\
6426.78951 & OGLE $V$ & 6426.92468 & OGLE $I$ & 6441.97851 & OGLE $I$ & 6457.03451 & OGLE $I$ \\
6472.07593 & OGLE $I$ & 6487.13620 & OGLE $I$ & 6502.21365 & OGLE $I$ & 6517.39049 & OGLE $I$ \\
6532.35388 & OGLE $I$ & 6547.18638 & OGLE $I$ & 6562.62936 & OGLE $I$ & 6727.97639 & OGLE $I$ \\
6743.01547 & OGLE $I$ & 6758.08988 & OGLE $I$ & 6773.14788 & OGLE $I$ & 6788.20890 & OGLE $I$ \\
6803.26330 & OGLE $I$ & 6818.32640 & OGLE $I$ & 6833.47493 & OGLE $I$ & 6848.41703 & OGLE $I$ \\
6863.52661 & OGLE $I$ & 6878.38815 & OGLE $I$ & 6893.71983 & OGLE $I$ & 6908.64521 & OGLE $I$ \\
6923.69951 & OGLE $I$ & 6938.74311 & OGLE $I$ & 7089.27569 & OGLE $I$ & 7119.49033 & OGLE $I$ \\
7134.54345 & OGLE $I$ & 7149.58258 & OGLE $I$ & 7164.59362 & OGLE $I$ & 7179.58812 & OGLE $I$ \\
7194.62770 & OGLE $I$ & 7194.64072 & OGLE $V$ & 7209.59294 & OGLE $I$ & 7224.73630 & OGLE $I$ \\
7254.84739 & OGLE $I$ & 7269.89980 & OGLE $I$ & 7465.57414 & OGLE $I$ & 7480.55038 & OGLE $I$ \\
7495.76674 & OGLE $I$ & 7495.78722 & OGLE $V$ & 7510.76507 & OGLE $I$ & 7525.80847 & OGLE $I$ \\
7555.89738 & OGLE $I$ & 7570.94766 & OGLE $I$ & 7585.94670 & OGLE $I$ & 7601.07270 & OGLE $I$ \\
7616.14207 & OGLE $I$ & 7631.35994 & OGLE $I$ & 7646.33782 & OGLE $I$ & 7811.93193 & OGLE $I$ \\
7826.92400 & OGLE $I$ & 7841.94562 & OGLE $I$ & 7856.99408 & OGLE $I$ & 7872.02760 & OGLE $I$ \\
7902.12883 & OGLE $I$ & 7917.17639 & OGLE $I$ & 7932.20728 & OGLE $I$ & 7947.32011 & OGLE $I$ \\
7962.44285 & OGLE $I$ & 7992.45827 & OGLE $I$ & 8007.54155 & OGLE $V$ & 8173.08685 & OGLE $I$ \\
8203.19506 & OGLE $I$ & 8233.83493 & OGLE $V$ & 8248.37187 & OGLE $I$ & 8263.61242 & OGLE $I$ \\
8278.46220 & OGLE $I$ & 8293.66367 & OGLE $I$ & 8308.60021 & OGLE $I$ & 8308.67979 & OGLE $V$ \\
8338.67907 & OGLE $I$ & 8368.78145 & OGLE $I$ & 8383.82959 & OGLE $I$ & 8549.52148 & OGLE $I$ \\
8564.54226 & OGLE $I$ & 8579.58005 & OGLE $I$ & 8594.66863 & OGLE $I$ & 8609.91311 & OGLE $I$ \\
8624.52450 & OGLE $I$ & 8639.72100 & OGLE $I$ & 8654.78410 & OGLE $I$ & 8669.83042 & OGLE $I$ \\
8684.88885 & OGLE $I$ & 8699.94198 & OGLE $I$ & 8714.99180 & OGLE $I$ & 8715.55229 & OGLE $V$ \\
8730.04632 & OGLE $I$ & 8745.62381 & OGLE $I$ & 8910.77530 & OGLE $I$ & 9798.81389 & OGLE $I$ \\
9813.86193 & OGLE $I$ & 9843.97587 & OGLE $I$ & 9859.03661 & OGLE $I$ & 10054.63659 & OGLE $I$ \\
10069.77950 & OGLE $I$ & 10084.81149 & OGLE $I$ & 10099.76916 & OGLE $I$ & 10114.96810 & OGLE $I$ \\
10129.96352 & OGLE $I$ & 10145.03145 & OGLE $I$ & 10160.08397 & OGLE $I$ & 10175.13014 & OGLE $I$ \\
10190.44561 & OGLE $I$ & 10415.99126 & OGLE $I$ & 10461.14884 & OGLE $I$ & 10476.19948 & OGLE $I$ \\
10491.25594 & OGLE $I$ & 10506.30313 & OGLE $I$ & 10521.42963 & OGLE $I$ & 10536.39236 & OGLE $I$ \\
10551.59017 & OGLE $I$ & 10777.27623 & OGLE $I$ & 10792.33578 & OGLE $I$ & 10807.38858 & OGLE $I$ \\
10822.43814 & OGLE $I$ & 10852.45488 & OGLE $I$ & 10867.59026 & OGLE $I$ & 10882.61616 & OGLE $I$ \\
10897.67440 & OGLE $I$ & 10912.65120 & OGLE $V$ & 10912.73109 & OGLE $I$ &  &  \\
\bottomrule
\end{tabular}
\tablefoot{$T_{\rm min}$ is given as $\mathrm{HJD}-2450000$. The listed minima are the representative primary-eclipse timings used for the O--C fit; MACHO and EROS timings use the corrected time conventions discussed in the text.}
\end{table}

\clearpage
\datasettable
\begin{table}[!ht]
\centering
\caption{Assumptions and prescribed variability of the synthetic light-curve tests.}
\label{tab:model_assumptions}
\small
\setlength{\tabcolsep}{3pt}
\begin{tabularx}{\textwidth}{@{}l l >{\raggedright\arraybackslash}p{0.29\textwidth}
 >{\raggedright\arraybackslash}p{0.22\textwidth} >{\raggedright\arraybackslash}X@{}}
\hline\hline
Model & Precession & Disk and impact-region behavior & Donor brightness & Purpose\\
\hline
M0 & No & Fixed structure and brightness distribution & Fixed &
Static control for spurious cyclic eclipse-center shifts\\
M1 & Yes & Rigid disk with fixed dimensions and temperature; only orientation changes &
Fixed & Isolate disk orientation\\
M2 & Yes & Disk and rim-region parameters imported from the 20 coplanar
Djura\v{s}evi\'c light-curve solutions; precession imposed on this sequence &
Fixed & Test precession combined with the disk states inferred from the observations\\
M3 & Yes & Only the central and outer half-heights follow the
Djura\v{s}evi\'c solutions; other disk parameters stay at their means &
Fixed & Isolate disk-height variations combined with precession\\
M4 & Yes & Fixed mean diagnostic disk; hot region at the ballistic
stream--rim intersection; fixed bright--hot angular separation &
Circular cool region with sinusoidal longitude migration &
Test orientation, impact-region emission, and donor asymmetry together\\
M5 & Yes & Precessing disk-plus-impact baseline &
Four extended patterns with sinusoidal amplitudes; calibrated patterns
and coefficients remain frozen &
Test extended donor asymmetries against eclipse minima and photometry\\
\hline
\end{tabularx}
\tablefoot{M2's 20 states originate from independent coplanar fits with the
Djura\v{s}evi\'c code. M3 uses only the half-height sequence from those fits.
In M4 and M5 the impact region follows the calculated ballistic
L1 stream--rim intersection at each disk orientation; the stream itself
does not precess. The impact longitude is nearly constant in the binary
frame but varies in disk coordinates. Impact-efficiency changes, stream
overflow, and the disk's response to variable mass transfer are not modeled.
In M5, {frozen} means fixed spatial patterns and modulation coefficients
after calibration, not a constant brightness distribution.}
\end{table}

\noindent{Timing check of the original Djurašević-program fits.} For the test in Sect.~\ref{sec:original_roche_timings}, distinct from models M0–M5, we used the observed eclipse half-windows of 0.04 and 0.07 orbital cycles. Uniform orbital-phase sampling gives first-harmonic semi-amplitudes of the primary- and secondary-eclipse timing variations of \(0.175\times10^{-3}\) and \(0.173\times10^{-3}\) cycles, respectively. Applying the actual OGLE phases and photometric weights gives \(0.350\times10^{-3}\) and \(0.211\times10^{-3}\) cycles.

The primary model-to-observed amplitude ratio increases from 45.7\% to 91.5\%, whereas the secondary remains at only 4.9–5.9\%. Thus, the secondary amplitude deficit persists after matching the observational sampling. 

Symmetrized model eclipses yield zero quadratic displacement under uniform sampling, but OGLE sampling produces 42.5\% of the observed primary harmonic amplitude. This demonstrates sensitivity to sampling and eclipse shape, not that the observed primary variation is entirely artificial. 

\twocolumn
\begin{table*}[t]
\centering\small
\caption{OGLE minima and differential photometry over the long cycle.}
\label{tab:observed_minima}
\begin{tabular}{rrrrrr}
\hline\hline
$\Phi_{\rm L}$ & Primary & Secondary & $\delta I_0$ & $\delta I_{0.25}$ & $\delta I_{0.5}$\\
\hline
0.025 & 0.550 (0.109) & 1.513 (0.652) & -0.465 (4.009) & -22.390 (0.539) & -42.035 (1.111)\\
0.075 & 1.169 (0.072) & 0.700 (0.320) & -0.864 (4.114) & -20.427 (0.588) & -39.393 (1.202)\\
0.125 & 0.584 (0.083) & 3.982 (0.632) & 0.375 (4.153) & -17.217 (0.697) & -32.093 (1.507)\\
0.175 & 1.522 (0.060) & 5.841 (0.371) & -0.250 (3.862) & -12.292 (0.886) & -20.375 (1.820)\\
0.225 & 1.401 (0.080) & 5.610 (0.378) & -1.636 (3.433) & -4.945 (1.014) & -7.407 (1.972)\\
0.275 & 1.082 (0.111) & 7.485 (0.425) & -0.956 (3.169) & 4.673 (1.083) & 6.999 (2.130)\\
0.325 & 1.235 (0.067) & 5.725 (0.380) & 2.669 (3.275) & 14.895 (1.070) & 22.548 (2.163)\\
0.375 & 1.503 (0.100) & 3.915 (0.274) & 6.779 (3.409) & 23.052 (1.006) & 36.034 (1.915)\\
0.425 & 1.451 (0.074) & 1.391 (0.304) & 6.978 (3.509) & 28.168 (0.979) & 46.237 (1.687)\\
0.475 & 2.609 (0.111) & 1.379 (0.378) & 2.432 (3.522) & 30.457 (0.996) & 52.654 (1.561)\\
0.525 & 0.680 (0.125) & 0.969 (0.298) & -4.496 (3.679) & 29.280 (1.132) & 53.772 (1.745)\\
0.575 & 1.099 (0.126) & -2.478 (0.372) & -10.816 (3.658) & 23.123 (1.331) & 48.437 (2.062)\\
0.625 & 2.739 (0.091) & -0.572 (0.351) & -13.146 (3.532) & 13.620 (1.491) & 38.069 (2.400)\\
0.675 & 2.439 (0.088) & -1.614 (0.402) & -10.182 (3.637) & 4.559 (1.583) & 22.528 (2.730)\\
0.725 & 0.959 (0.077) & -2.185 (0.363) & -2.189 (3.877) & -2.722 (1.548) & 2.483 (2.815)\\
0.775 & 3.374 (0.134) & 1.492 (0.259) & 5.783 (3.948) & -8.648 (1.378) & -18.065 (2.711)\\
0.825 & 1.381 (0.078) & -5.214 (0.362) & 7.810 (3.905) & -16.425 (1.163) & -39.065 (2.302)\\
0.875 & 1.239 (0.390) & -5.591 (1.055) & 6.083 (3.793) & -21.613 (0.932) & -45.257 (1.275)\\
0.925 & 1.607 (0.076) & -1.580 (0.428) & 4.162 (3.852) & -22.241 (0.670) & -43.401 (1.157)\\
0.975 & 1.878 (0.100) & -1.866 (0.326) & 1.930 (3.915) & -22.907 (0.548) & -42.672 (1.087)\\
\hline
\end{tabular}
\tablefoot{Quadratic displacements are in $10^{-3}$ orbital cycles; magnitudes are in mmag relative to the mean at each orbital phase. Parentheses give formal errors in the same units, not last-digit uncertainties. Timings use disjoint bins; photometric estimates use overlapping weights.}
\end{table*}

\begin{table*}[t]
\centering\small
\caption{Observed profile coefficients for the primary (1) and secondary (2) eclipses.}
\label{tab:observed_modes}
\begin{tabular}{rrrrrrrrrrr}
\hline\hline
$\Phi_{\rm L}$ & $c_1$ & $\alpha_1$ & $q_{D,1}$ & $q_{O,1}$ & $q_{W,1}$ & $c_2$ & $\alpha_2$ & $q_{D,2}$ & $q_{O,2}$ & $q_{W,2}$\\
\hline
0.025 & 15.9661 & 1.0585 & -161.1 & 4.32 & -1.76 & 16.0101 & 0.9509 & -289.3 & -5.07 & -15.07\\
0.075 & 15.9684 & 1.0566 & 46.6 & 2.23 & -1.87 & 16.0136 & 0.9399 & -861.1 & -3.17 & -12.14\\
0.125 & 15.9771 & 1.0454 & 276.5 & 0.48 & -1.20 & 16.0208 & 0.9391 & -1379.5 & -0.17 & -6.34\\
0.175 & 15.9885 & 1.0291 & 387.4 & -0.76 & 1.45 & 16.0319 & 0.9554 & -1795.7 & 4.83 & -5.98\\
0.225 & 15.9982 & 1.0146 & 391.3 & -1.09 & 2.93 & 16.0443 & 0.9729 & -2056.0 & 9.93 & -9.89\\
0.275 & 16.0077 & 1.0009 & 287.2 & -0.82 & 2.05 & 16.0559 & 0.9962 & -2381.7 & 13.19 & -11.26\\
0.325 & 16.0190 & 0.9846 & 97.2 & 0.88 & -0.12 & 16.0665 & 1.0356 & -2865.4 & 14.36 & -10.36\\
0.375 & 16.0301 & 0.9663 & -76.6 & 4.22 & -1.10 & 16.0752 & 1.0817 & -3154.3 & 12.97 & -9.38\\
0.425 & 16.0382 & 0.9511 & -151.3 & 7.10 & -1.38 & 16.0821 & 1.1197 & -2869.1 & 9.28 & -9.51\\
0.475 & 16.0429 & 0.9417 & -144.4 & 7.89 & -1.57 & 16.0875 & 1.1359 & -1752.1 & 3.66 & -11.31\\
0.525 & 16.0442 & 0.9390 & -136.4 & 6.49 & -1.35 & 16.0894 & 1.1224 & -292.9 & -2.80 & -10.35\\
0.575 & 16.0418 & 0.9435 & -185.1 & 4.32 & -0.38 & 16.0844 & 1.0949 & 1593.1 & -9.40 & -1.76\\
0.625 & 16.0314 & 0.9615 & -234.5 & 2.64 & -1.30 & 16.0749 & 1.0768 & 3215.0 & -13.97 & 3.79\\
0.675 & 16.0163 & 0.9865 & -184.1 & 2.26 & -2.80 & 16.0618 & 1.0585 & 4029.0 & -17.83 & 1.59\\
0.725 & 16.0045 & 1.0029 & -106.8 & 4.09 & -1.49 & 16.0485 & 1.0123 & 3945.6 & -18.83 & -4.48\\
0.775 & 15.9942 & 1.0150 & -80.8 & 6.65 & -0.33 & 16.0370 & 0.9563 & 3483.8 & -16.88 & -11.48\\
0.825 & 15.9841 & 1.0283 & -124.5 & 8.22 & -2.01 & 16.0271 & 0.8947 & 2748.4 & -13.68 & -20.77\\
0.875 & 15.9768 & 1.0401 & -235.7 & 7.36 & -3.91 & 16.0163 & 0.9168 & 1470.9 & -10.08 & -18.21\\
0.925 & 15.9718 & 1.0492 & -325.4 & 6.03 & -3.83 & 16.0092 & 0.9621 & 722.2 & -7.69 & -13.09\\
0.975 & 15.9680 & 1.0556 & -301.1 & 5.14 & -2.52 & 16.0084 & 0.9651 & 218.8 & -6.37 & -13.92\\
\hline
\end{tabular}
\tablefoot{Coefficients use Eq.~\ref{eq:profile_modes}: $c$ in mag, $\alpha$ dimensionless, $q_D$ in $10^{-6}$ orbital cycles, and $q_O,q_W$ in mmag. The overlapping long-phase windows make neighboring rows correlated.}
\end{table*}

\begin{figure*}[!b]
\sidecaption
\includegraphics[width=11.4cm]{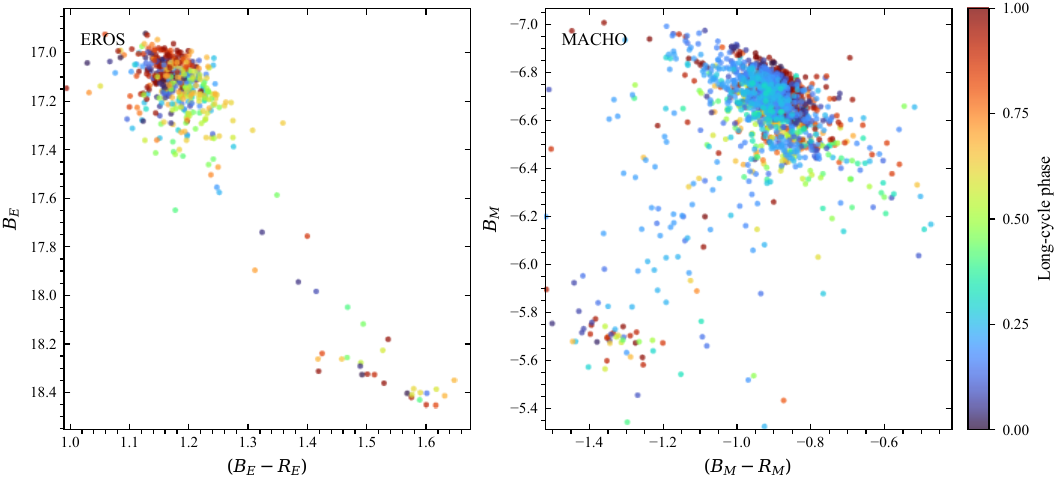}
\caption{Color--magnitude diagrams for the EROS and MACHO data: $B_E$ versus
$(B_E-R_E)$ (left panel) and $B_M$ versus $(B_M-R_M)$ (right panel).
All orbital phases are included. The color scale beside the right panel
gives the linear long-cycle phase for both panels.}
\label{fig:eros_macho_cmd}
\end{figure*}
\clearpage
\lightcurveparameterstable

\clearpage

\begin{figure*}
\scalebox{1}[1]{\includegraphics[angle=0,width=18cm,clip]{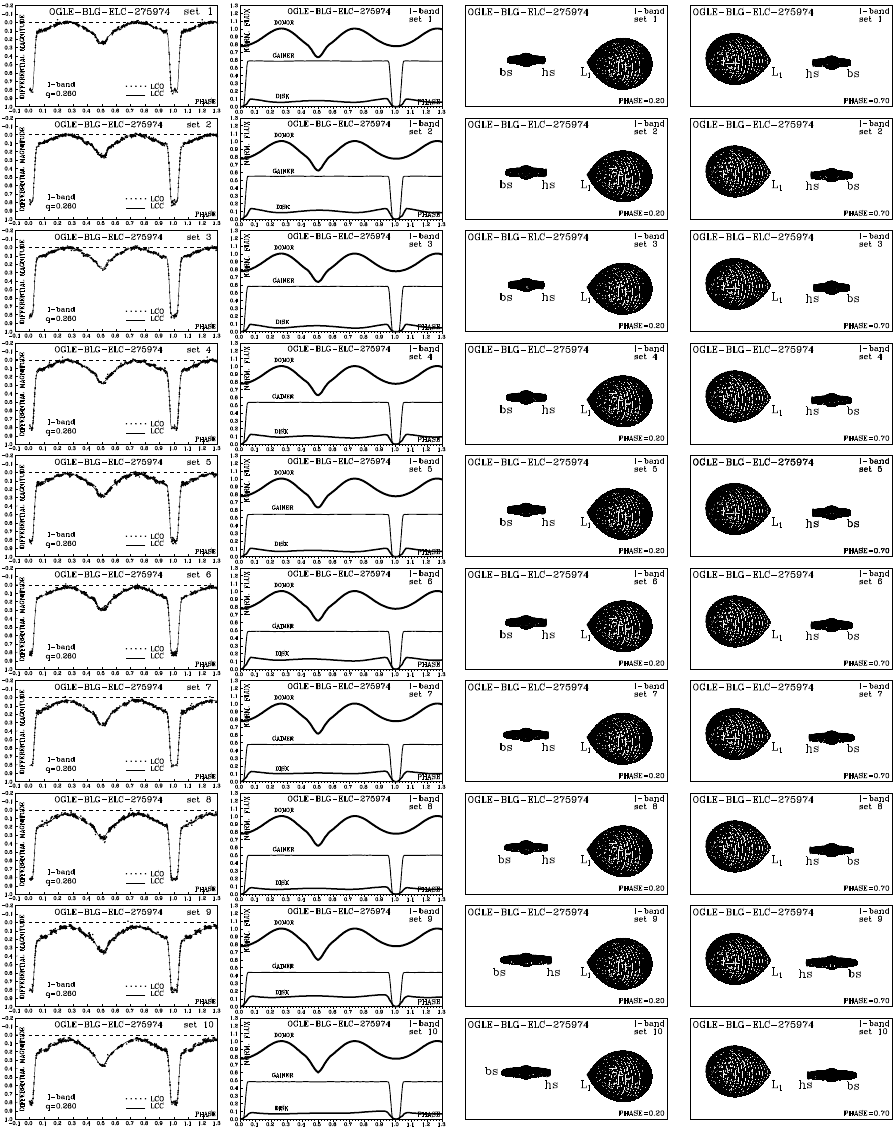}}
\caption{Coplanar orbital light-curve fits for sets 1--10, with fluxes
normalized to the donor flux at $\Phi_{\rm orb}=0.25$, together with schematic
illustrations.  Disk tilt and nodal precession are not included in these
phase-resolved Roche-geometry solutions.}
\label{fig:LC1}
\end{figure*}

\begin{figure*}
\scalebox{1}[1]{\includegraphics[angle=0,width=18cm,clip]{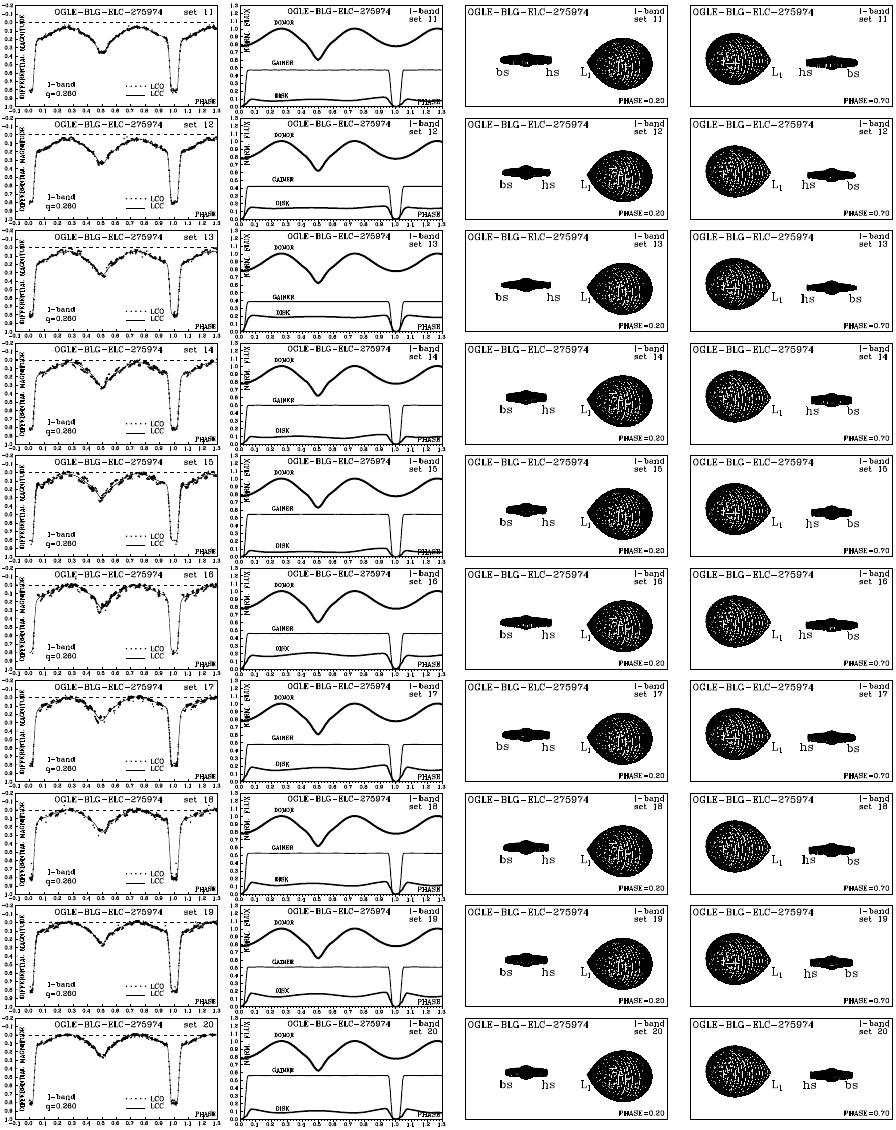}}
\caption{Coplanar orbital light-curve fits for sets 11--20, with fluxes
normalized to the donor flux at $\Phi_{\rm orb}=0.25$, together with schematic
illustrations.  Disk tilt and nodal precession are not included in these
phase-resolved Roche-geometry solutions.}
\label{fig:LC2}
\end{figure*}

\clearpage
\onecolumn

\section{Detailed rigid-precession diagnostics}
\label{app:rigid_precession}

This appendix provides the detailed timing and photometric results for the
rigid mean-disk precession grid discussed in the main text.

\begin{table}[ht!]
\caption{Detailed rigid-precession diagnostic: rigid mean-disk precession grid (M1) and its synthetic photometric ranges.}
\label{tab:precession_results}
\centering
\begin{tabular}{lrrrrrrr}
\hline\hline
Case & $A_{\rm min,1}$ & $A_{\rm min,2}$ & $A_{\rm min,2}/A_{\rm min,1}$ & $\chi^2_\nu$ &
$\Delta m_{0}$ & $\Delta m_{0.25}$ & $\Delta m_{0.5}$ \\
 & \multicolumn{2}{c}{$(10^{-3}$ orbital cycles)} & & &
\multicolumn{3}{c}{(mag)} \\
\hline
Observed & 0.383 & 3.552 & 9.28 & -- & 0.0210 & 0.0534 & 0.0990 \\
Coplanar control & 0.000 & 0.000 & -- & -- & 0.000 & 0.000 & 0.000 \\
$\beta=1.0^\circ$ & 0.316 & 0.126 & 0.40 & 66.80 & 0.0219 & 0.1478 & 0.1728 \\
$\beta=3.5^\circ$ & 1.158 & 0.498 & 0.43 & 93.03 & 0.0333 & 0.2183 & 0.2454 \\
$\beta=6.5^\circ$ & 2.043 & 0.986 & 0.48 & 170.54 & 0.0634 & 0.2975 & 0.3274 \\
\hline
\end{tabular}
\tablefoot{$A_{\rm min,1}$ and $A_{\rm min,2}$ are the first-harmonic semi-amplitudes of the
primary- and secondary-eclipse $O-C$ curves in orbital cycles. The
$\chi^2_\nu$ values use 37 degrees of freedom after one common nodal-phase
offset and one constant offset per eclipse.  The magnitude ranges are
geometrical-radiative diagnostics of the simplified blackbody model and are
not used as an absolute photometric fit.  Specifically,
$\Delta m_{0}$, $\Delta m_{0.25}$, and $\Delta m_{0.5}$ are the peak-to-peak
magnitude ranges (maximum minus minimum of the 20 measurements in the observed row) over one precession cycle at fixed orbital phases 0,
0.25, and 0.5, respectively. To compare each rigid model with both observed
timing curves, we adjusted a single initial disk orientation shared by the
two eclipses. At long-cycle phase zero, the projected disk normal points at
$\Omega_0=259.52^\circ$, $327.31^\circ$, and $327.18^\circ$ from $+x$
toward $+y$ for the three respective tilts
(Eq.~\ref{eq:disk_normal}); these are fitted orientation offsets, not
independent measurements of the disk node.}
\end{table}

\begin{figure}[H]
\centering
\includegraphics[width=0.85\textwidth]{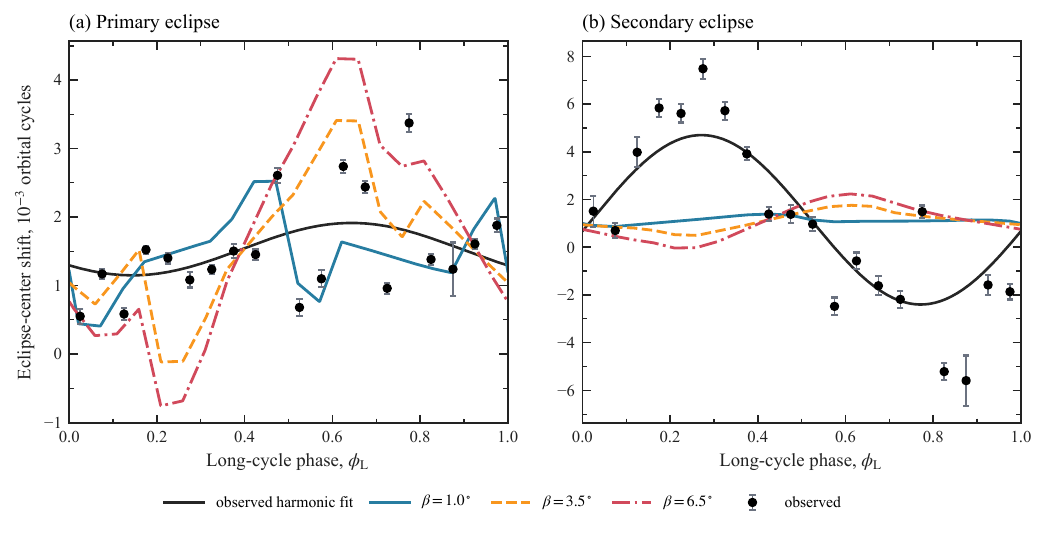}
\caption{Observed eclipse-center shifts and the original rigid mean-disk
precession grid.  Black points and curves show the measurements and their
weighted first harmonics; colored curves show the synthetic timings after a
common nodal-phase offset and one constant offset per eclipse. These curves
illustrate the rigid-disk case M1; Fig.~\ref{fig:validation_summary} compares
the timing and photometric constraints across the model hierarchy.}
\label{fig:precession_comparison}
\end{figure}

\section{Bolometric interpretation of the hot-region parameters}
\label{app:bolometric_proxy}

\begingroup  An illustrative motivation assumes free fall from rest
at the gainer--$L_1$ distance $r_{L1}$ in the gainer's point-mass potential.
For $R=R_{\rm disk}$, $v^2/2=GM_1(1/R-1/r_{L1})$.
Dissipating only normal kinetic energy gives
\begin{equation}
L_{\rm diss}\simeq\frac{|\dot M_2|v^2\cos^2\psi}{2}
=\eta\tau\frac{GM_1|\dot M_2|}{R},
\label{eq:impact_factors}
\end{equation}
where $\psi$ is the incidence angle to the rim normal, $\eta=\cos^2\psi$,
and $\tau=1-R/r_{L1}$. This illustration neglects donor gravity and disk
motion and provides no adopted factor values. Equating $L_{\rm diss}$ with
$L_{\rm hs}$ assumes efficient radiation and impact-dominated emission.
Constant $\eta\tau$ in Eq.~\ref{mdot} is an additional approximation:
$\tau$ depends on $R$ even at fixed $r_{L1}$.

Independently, blackbody emission gives $L_{\rm bol}=\sigma S T_{\rm hs}^4$
for area $S$; monochromatic flux scales with projected visible area times
the Planck intensity $B_\lambda(T_{\rm hs})$. The $I$-band fits provide
$T_{\rm hs}=A_{\rm hs}T_{\rm disk}$ and geometry, not a constant bolometric
correction. Temperature--area degeneracy and variable impact geometry or
overflow limit this conditional relative mass-transfer proxy.
\endgroup

\end{appendix}
\end{document}